\documentclass[aps,prapplied,onecolumn,nofootinbib,superscriptaddress]{revtex4-2}
\usepackage{amsmath,amssymb,amsthm,mathtools,bm}
\usepackage{booktabs}
\usepackage{graphicx}
\usepackage{algorithm}
\makeatletter\AtBeginDocument{\def\ftype@algorithm{8}}\makeatother
\usepackage{algpseudocode}
\usepackage{xcolor}
\usepackage{tikz}
\usepackage{pgfplots}
\pgfplotsset{compat=1.18}
\usetikzlibrary{quantikz2,decorations.pathreplacing}
\usepackage{microtype}
\usepackage[section]{placeins}
\usepackage[hidelinks]{hyperref}
\usepackage[capitalise]{cleveref}
 
\newtheorem{theorem}{Theorem}
\newtheorem{lemma}{Lemma}
\newtheorem{corollary}{Corollary}
\theoremstyle{remark}
\newtheorem{remark}{Remark}
 
\providecommand{\ket}[1]{\lvert #1\rangle}

\providecommand{\ketbra}[2]{\lvert #1\rangle\!\langle #2\rvert}
\newcommand{\RW}{\mathcal{R}_{W}}
\newcommand{\RWt}{\mathcal{R}_{\widetilde W}}
\newcommand{\Hloc}{H_{\mathrm{loc}}}
\newcommand{\Hsh}{H_{\mathrm{sh}}}
\newcommand{\INC}{\mathrm{INC}_b}
\newcommand{\DEC}{\mathrm{DEC}_b}

\begin{document}
 
\title{Quantum Simulation of Wave Propagation in Heterogeneous Media:
Logarithmic Gate Counts per Time-step on General Hardware Topology}
\author{Ahmed Shokry}
\affiliation{Department of Computer Science and Engineering, Pennsylvania State University, University Park, PA 16802, USA}
\author{Hsuan-Cheng Wu}
\affiliation{Department of Mathematics, Pennsylvania State University, University Park, PA 16802, USA}
\author{Abhishek Shringi}
\affiliation{Department of Computer Science and Engineering, Pennsylvania State University, University Park, PA 16802, USA}
\author{Xiantao Li}
\affiliation{Department of Mathematics, Pennsylvania State University, University Park, PA 16802, USA}
\author{Mahmut Taylan Kandemir}
\affiliation{Department of Computer Science and Engineering, Pennsylvania State University, University Park, PA 16802, USA}
\date{\today}
 
\begin{abstract}

Solving partial differential equations is a leading scientific application envisioned for quantum computing. For problems modeled by wave equations, waves often propagate in heterogeneous media, where variations in wave speed prevents the quantum Fourier transform from diagonalizing the wave operator. A finite-difference discretization gives a sparse Hamiltonian in the position basis, but its expansion in Pauli strings is usually not sparse.

We construct circuits for the variable-speed wave equation on uniform grids by exploiting the finite-difference stencil directly. A controlled shift brings the two amplitudes coupled across each grid edge to the same spatial address, so a single position-dependent rotation implements the entire weighted-shift factor. This identity is exact for arbitrary edge weights. For a varying speed in $C^2$, we compile the rotation using a piecewise-linear approximation on \(K\) intervals. At fixed \(K\), one Strang time step on a one-dimensional grid of \(N\) points uses \(O(\log N)\) two-qubit gates and has \(O(\log N)\) depth, including routing with only nearest-neighbor interactions on a line. The same $O(\log N)$ gate count and depth hold, up to a constant factor, on any hardware topology that contains a path of $2\log (N)$ qubits, a minimal topology requirement. We prove that the displacement error due to the coefficient interpolation grows at most linearly in time and is $O(K^{-2})$, independently of the grid resolution. 
Results from simulation and from transpilation to the native gates and topologies of the IBM Miami, IBM Torino, and IBM Brisbane confirm that the proposed algorithm has  $O(\log N)$ depth per time-step on every machine tested. Finally, we extend the construction to higher-dimensional grids. 

\end{abstract}
\maketitle
\section{Introduction}

The wave equation describes how a disturbance propagates through a medium, and it is the computational core of seismic imaging and full-waveform inversion~\cite{virieux2009}, acoustics, and electromagnetic simulation. In all these applications the medium is heterogeneous: the wave speed changes from one layer of rock, tissue, or material to another. Accurately capturing small-scale heterogeneities across a sufficiently large computational domain requires a vast number $N$ of grid points or finite-element cells. Classical solvers store all $N$ field values and update them at every time step~\cite{gustafsson1995,leveque2002}; consequently, their memory and runtime grow at least linearly with $N$, which becomes prohibitive for fine three-dimensional discretizations.

Quantum computers offer an exponential compression of this grid. The $N$ grid values are stored as the amplitudes of an $n=\log_2 N$ qubit state, the wave equation is rewritten as a first-order system with a Hermitian Hamiltonian $H$, and the solution is advanced by applying $e^{-iH\Delta t}$ for $M$ time steps~\cite{costa2019,lloyd1996}. In practice, each step is split into simpler factors using a product formula such as the Strang splitting~\cite{strang1968,childs2021trotter}. The exponential advantage is preserved only if each factor is compiled into a circuit whose size is polynomial in $n$ rather than in $N$.

Several quantum algorithms for the wave equation have been proposed. Oracle-based methods~\cite{costa2019,childs2021pde,montanaro2016} give query-complexity bounds but leave the cost of implementing the coefficient oracles open. Explicit gate-level circuits have also been developed~\cite{suau2021,sato2024}; the most scalable ones~\cite{sato2024} use $O(n^2)$ CNOT gates per time step for constant coefficients, and spectral methods diagonalize the constant-speed operator with the QFT, which itself costs $O(n^2)$ gates~\cite{coppersmith1994,nielsen2010}. However, these constructions assume a constant wave speed. When the wave speed $w(x)$ varies, the diagonal matrix $W$ of wave speeds does not commute with the shift operator, the QFT no longer diagonalizes $H$, and the position-dependent rotation $\sum_j R_y(\lambda w_j)\otimes\ketbra{j}{j}$ requires a uniformly controlled rotation with $O(N)$ gates~\cite{mottonen2004}. This removes the exponential advantage that motivated the quantum approach.

In this paper, we propose two quantum algorithms for the variable-speed wave equation that approximate the wave speed by $K=2^m$ line segments. Each segment is selected by the $m$ most significant qubits, and its line is encoded by $n-m+1$ controlled rotations, so the position-dependent rotation uses $K(n-m+1)$ controlled rotations, plus $O(Km)$ gates to compute and uncompute the $K$ segment flags, i.e., $O(Kn)$ gates instead of $O(N)$. The first algorithm decomposes the shift operator into $n$ carry terms and applies one coefficient rotation per term, giving $(n+2)K(n-m+1)$ controlled rotations and $O(Kn^2)$ gates per time step, i.e., $O(n^2)$ for a fixed $K$. The second algorithm compiles the entire shift Hamiltonian with a single coefficient rotation placed between a controlled decrement and a controlled increment, which reduces the cost to $3K(n-m+1)$ controlled rotations and $O(Kn)$ gates, i.e., $O(n)$ for a fixed $K$. We further extend the proposed algorithm to two-dimensional grids, where one controlled shift per direction and a continuous triangle approximation of the wave speed keep the cost at $O(n)$ per time step, and we outline the extension to three dimensions. We also show that this linear complexity does not require all-to-all connectivity: on a square-lattice topology, placing the spatial qubits and the ancilla qubits on two neighboring rows lets both the controlled shift and the coefficient rotation run with nearest-neighbor gates in $O(n)$ depth. Hence the algorithm has the same $O(n)$ bound on any hardware topology that contains a path of $2n$ qubits, such as a line, a square lattice, or a heavy-hex lattice; only the constant factor changes. Specifically, our contributions are:
\begin{itemize}
  \item A line-segment encoding of the wave speed whose circuit is exact for the fitted lines and uses $K(n-m+1)$ controlled rotations (\cref{sec:segments}).
  \item A carry-based algorithm with $O(Kn(n-m+1))$ controlled rotations and $O(Kn^2)$ gates per step (\cref{sec:alg1}) and a shift-conjugated algorithm with $O(K(n-m+1))$ controlled rotations and $O(Kn)$ gates per step (\cref{sec:alg2}). The latter is linear in $n$ for a fixed $K$, asymptotically below the $O(n^2)$ gate count of a single QFT, while solving a problem to which the QFT cannot be applied.
  \item A linear-depth implementation of both the controlled shift and the coefficient rotation on a square lattice, in which the component qubit and the segment flag sweep along a row of ancilla qubits next to the spatial qubits (\cref{sec:layout}).
  \item An extension of the shift-conjugated algorithm to two-dimensional $N_x\times N_y$ grids, with one controlled shift per direction and a continuous triangle approximation of the wave speed, which keeps the $O(n)$ cost per time step (\cref{sec:twod}).
  \item An error analysis showing that the wave-speed error is $O(1/K^2)$, that the Hamiltonian error is bounded by $2N$ times the wave-speed error, and that the displacement error of the wave grows at most linearly in time and is $O(1/K^2)$ independently of $N$ (\cref{sec:error}). We also bound the number of Strang steps needed for a target accuracy (\cref{sec:background}).
\end{itemize}

We implement proposed algorithms in Qiskit~\cite{qiskit2024}, evaluate them on a statevector simulator, and transpile them to different IBM processor topologies: IBM Miami, IBM Torino, and IBM Brisbane. Results reveal that both circuits reproduce the target Strang time step to within $2.7\times10^{-14}$. The second algorithm uses exactly $20n-12$ CNOT gates per time step for $K=1$ and $62n-12$ for $K=4$, compared to $19n^2-11n$ and $31n^2+39n$ for the first, an $11\times$ reduction at $n=12$ for $K=1$ and $732$ versus $4{,}932$ CNOT gates, a $6.7\times$ reduction, for $K=4$. Increasing $K$ from $4$ to $32$ reduces the solution error from $6\%$ to below $0.31\%$ for both $64$ and $256$ grid points. In two dimensions, the triangle approximation keeps the CNOT count of one time step linear in $n$, and reproduces the exact energy exchange on a $16\times16$ grid to within $0.005$.

The rest of the paper is organized as follows. \Cref{sec:related} reviews related work. \Cref{sec:background} gives the mathematical formulation of the wave equation and explains why the QFT cannot be used with a variable wave speed. \Cref{sec:segments} presents the line-segment encoding of the wave speed. \Cref{sec:alg1,sec:alg2} give the details of the two proposed algorithms, including their linear-depth layout on a square lattice, and \cref{sec:twod} extends the second one to two and three dimensions. \Cref{sec:error} analyzes the approximation error. We present the experimental results in \cref{sec:results}. Finally, \cref{sec:conclusion} concludes the paper.

\section{Related Work}\label{sec:related}

Quantum algorithms for wave propagation differ in how they encode the partial differential equation, how they implement the time evolution, and how they extract the output. As a result, the qubit count, the oracle complexity, the logical gate count, the native depth on hardware, the number of product-formula steps, and the measurement cost are different resource measures that cannot be compared directly. We group representative work by circuit construction below and summarize the reported scalings in \cref{tab:scaling}.

\begin{table}[!t]
\centering
\caption{Representative quantum algorithms for the wave equation. Here, $N$ is the number of grid points per dimension, $n=\log_2N$, $d$ is the spatial dimension, $T$ is the evolution time, $\varepsilon$ is the target error, $k_{\max}$ is the largest retained wavenumber, and $K$ is the number of segments. The medium column states whether the wave speed is constant (homogeneous) or spatially varying (heterogeneous); for Arseniev et al.~\cite{arseniev2024high}, the formulation allows a variable speed, but the reported experiments use a constant one.}\label{tab:scaling}
\small
\resizebox{\linewidth}{!}{%
\begin{tabular}{@{}lllcc@{}}
\toprule
Reference & Approach & Medium & Qubits & Depth or gate count\\
\midrule
Costa et al.~\cite{costa2019} & Hamiltonian simulation & homogeneous & $O(dn)$ & $\mathrm{polylog}(N)$ queries\\
Suau et al.~\cite{suau2021} & Resource benchmark & homogeneous & $O(n)$ & $O(N^{3/2}\log^2N)$\\
Sato et al.~\cite{sato2024} & Explicit FD Hamiltonian & homogeneous & $dn$ & $O(dn^3T^2/\varepsilon)$\\
Arseniev et al.~\cite{arseniev2024high} & Trotter, high-order FD & heterogeneous$^{*}$ & $O(dn)$ & $\widetilde O(N^2)$ steps\\
Arseniev and Zacharov~\cite{arseniev2025variable}
& Grouped Pauli rotations & blockwise constant
& $O(dn)$ & $O(B^{d-1}N\log N)$ gates per step\\
Wright et al.~\cite{wright2024noisy} & Low-mode QFT & homogeneous & $dn+O(1)$ & $O(n^2)$\\
Lubasch et al.~\cite{lubasch2025fourier} & QFT and QSVT & homogeneous & $dn+O(1)$ & $\widetilde O(d^3k_{\max}^2nT^2/\varepsilon)$\\
Shringi et al.~\cite{shringi2026structure} & Low-mode QFT on H2-2
& homogeneous & $dn+O(1)$ & $O(n^2)$ gates at fixed $k_{\max}$\\
\textbf{This work} & \textbf{Shift conjugation} & \textbf{heterogeneous} & $\bm{O(dn)}$ & $\bm{O(Kn)}$ \textbf{per step}\\
\bottomrule
\end{tabular}}
\end{table}

\paragraph{Classical techniques.} Finite-difference and finite-volume solvers for the variable-speed wave equation~\cite{gustafsson1995,leveque2002} are the standard in seismic imaging~\cite{virieux2009}. They handle arbitrary wave speeds, but their memory and per-step running time grow linearly with $N$.

\paragraph{Fault-tolerant Hamiltonian simulation and linear-system algorithms.}
Costa et al.~\cite{costa2019} factorized finite-difference Laplacians to write the wave equation as a first-order Schr\"odinger equation under Dirichlet and Neumann boundary conditions, and bounded its complexity with sparse Hamiltonian simulation~\cite{berry2015,low2019}. They also discussed the Klein--Gordon and Maxwell equations. These methods target fault-tolerant quantum computers. Their complexity is stated as the number of queries to a block encoding. For the wave equation with variable speed, finite element discretization, together with block-encoding and QSVT, is presented in \cite{pdebook}.  The gate cost of constructing such a block encoding, which requires arithmetic on the variable coefficient and multi-controlled gates over the ancilla register, is not included in the query count, and its cost on hardware further depends on the qubit connectivity. Suau et al.~\cite{suau2021} analyzed an explicit implementation of this approach and, for a one-dimensional benchmark with a first-order product formula, obtained a gate count of $O(N^{3/2}\log^2N\,T^{3/2}/\sqrt{\varepsilon})$, concluding that error-corrected hardware would be required. Childs, Liu, and Ostrander~\cite{childs2021pde} developed high-precision algorithms for linear PDEs that combine adaptive-order finite differences or spectral methods with quantum linear-system algorithms, and Montanaro and Pallister~\cite{montanaro2016} studied the finite element method. These works are likewise fault-tolerant algorithms: they mainly address boundary-value problems, assume oracle access to the coefficients, and use a different output model from the time stepping studied here. In contrast, every gate of our circuits is explicit, including the encoding of the wave speed, and acts on neighboring qubits along a path of qubits, which is available on any hardware topology that contains such a path.

\paragraph{Explicit finite-difference circuits.} Sato et al.~\cite{sato2024} constructed explicit Hamiltonian-simulation circuits for linear hyperbolic PDEs on a $d$-dimensional lattice with $dn$ qubits, reporting $O(dn^3T^2/\varepsilon)$ nonlocal gates, or $O(dn^{2.5}T^{1.5}/\varepsilon^{0.5})$ with an alternative construction, together with a small wave-equation experiment on IBM hardware. 
Arseniev et al.~\cite{arseniev2024high} decomposed banded finite-difference matrices into commuting groups of Pauli strings and studied higher-order stencils; higher-order discretizations reduce the number of grid qubits needed for a given spatial accuracy, but not the number of Trotter steps. Closest to our setting, Schade et al.~\cite{schade2024elastic} transformed the one-dimensional heterogeneous elastic wave equation into Schr\"odinger form while preserving sparsity, and ran a seven-point example on IBM hardware, where noise dominated at large circuit depth. 

Arseniev and Zacharov~\cite{arseniev2025variable} give an explicit
gate count for the same divergence-form wave equation with homogeneous
Dirichlet boundaries and a blockwise-constant speed. For $N$ grid points
and $B$ speed blocks per coordinate direction, their grouped Pauli
construction uses $O(N\log N)$ one- and two-qubit gates per second-order
step in one dimension and $O(BN\log N)$ on a square two-dimensional
grid, at fixed stencil width. On periodic grids, our shift-conjugation
construction uses $O(K\log N)$ gates per Strang step, where $K$ is the
total number of linear segments in one dimension or rectangular tiles
in two dimensions. With the material partition held fixed as the grid
is refined, the respective per-step upper bounds are therefore
$O(N\log N)$ and $O(\log N)$. A comparison at fixed solution accuracy
would also have to account for the error in representing the speed
profile and the number of steps required to reach the same final time.

\paragraph{Fourier-space circuits.} Wright et al.~\cite{wright2024noisy} built a low-mode QFT circuit for the one-dimensional acoustic wave equation and ran it on a Quantinuum H1-1 trapped-ion processor, with an evolution circuit of depth $O(n^2)$ and an infidelity of $O(T^2/N^4)$ for smooth, effectively band-limited initial data. Lubasch et al.~\cite{lubasch2025fourier} developed a broader QFT and quantum singular value transformation framework for the advection, heat, acoustic wave, and Poisson equations. For the acoustic wave equation, they distinguish a general construction of depth $\widetilde O\bigl(dn[TN+\log(1/\varepsilon)]\bigr)$ from a construction for smooth fields of depth $\widetilde O(d^3k_{\max}^2nT^2/\varepsilon)$, excluding the QFT, where $k_{\max}$ is the largest retained wavenumber. Both approaches rely on the QFT diagonalizing the wave operator, which holds only for a constant wave speed: as we explain in \cref{sec:background}, a variable wave speed couples all Fourier modes, and the QFT itself costs $O(n^2)$ gates~\cite{coppersmith1994,nielsen2010}, as does QFT-based arithmetic~\cite{draper2000}. Our algorithms work in the position basis, where the variable wave speed is diagonal, and the second uses $O(n)$ gates per time step, below the cost of a single QFT.

\paragraph{Other approaches.} Other near-term strategies for differential equations do not use the coherent Hamiltonian evolution of an amplitude-encoded field. Zanger et al.~\cite{zanger2021quantum} implemented classical integration formulas for small ordinary differential equations with fixed-point digital circuits and on a quantum annealer, and Schillo and Sturm~\cite{schillo2025variational} trained variational circuits with parameter-shift gradients on IBM hardware. A separate line simulates relativistic wave equations: Gerritsma et al.\ simulated the Dirac equation~\cite{gerritsma2010dirac} and the Klein paradox~\cite{gerritsma2011klein} with the internal and motional states of trapped ions, and Kapil et al.~\cite{kapil2018quantum} proposed a two-qubit circuit for the Klein--Gordon equation. These methods use different encodings and outputs, so their costs are not directly comparable with ours.

\paragraph{Our position.}
For homogeneous acoustic waves, Fourier-space circuits exploit the independent
evolution of spatial modes. Shringi et al.~\cite{shringi2026structure} used
this structure to measure subdomain kinetic energy on a trapped-ion processor
in one and two dimensions. Explicit circuits have also been developed for
heterogeneous media. Arseniev and Zacharov~\cite{arseniev2025variable}
treated the same divergence-form wave equation studied here, grouping
commuting Pauli terms and deriving gate counts for blockwise-constant wave
speeds. For the related acoustic potential equation
$\phi_{tt}=c(\bm{x})^2\Delta\phi$, Sato et al.~\cite{sato2025spatial}
used Boolean minimization to compress a piecewise-constant speed field.
Here we approximate a smooth wave speed on a periodic grid by linear segments
in one dimension or by affine functions on triangular regions in two
dimensions. Conjugating a coefficient rotation by a controlled shift
implements each weighted-shift factor. In one dimension this gives
$O(Kn)$ gates and depth per Strang step on a nearest-neighbor path, where
$K$ is the number of segments and $n$ is the number of position qubits.
In two dimensions we obtain $O(K(n_x+n_y))$ logical gates per step for
$K$ rectangular tiles, each divided into two triangles. On a periodic grid of $N=2^n$ points, our position-space circuit
implements a complete Strang step using $O(Kn)$ one- and two-qubit
gates, including the rotations that encode the wave speed on $K$
linear segments. To our knowledge, this is the first explicit circuit
for the variable-speed divergence-form wave equation to achieve
$O(n)$ gates per second-order time step for fixed $K$. The step
requires no QFT and achieves $O(n)$ depth using only nearest-neighbor
gates in one dimension. In two dimensions, the gate count remains
linear in the total number of position qubits for a fixed number of tiles.

\section{Mathematical Formulation}\label{sec:background}

In this section, we give a brief mathematical formulation of the Hamiltonian form with the variable-speed wave equation. Then, we explain why the QFT-based circuits cannot be applied when the wave speed varies. \Cref{tab:notation} summarizes the notations used in this paper.

\begin{table}[t]
\centering
\caption{Summary of notations.}\label{tab:notation}
\small
\begin{tabular}{@{}ll@{}}
\toprule
Symbol & Meaning\\
\midrule
$N=2^n$, $h=1/N$ & number of grid points and grid spacing\\
$j=\sum_{i=0}^{n-1}2^i x_i$ & grid index stored in the spatial qubits $x_0$ (LSB), \dots, $x_{n-1}$\\
$b$ & component qubit: $b=0$ for $\bm v$, $b=1$ for $\bm p$\\
$p$, $\bm{v}$ & scalar wave field in \cref{eq:gen_conservative_wave}
and its directional auxiliary fields\\ 
$a_j$, $w_j=\sqrt{a_j}$ & sampled coefficient and wave speed, $w_j=\sqrt{a(x_j+h/2)}$\\
$W=\operatorname{diag}(w_j)$, $\widetilde W=\operatorname{diag}(\widetilde w_j)$ & exact and approximated wave-speed matrices\\
$S=\sum_j\ketbra{j}{j+1}$, $D=(S-I)/h$ & cyclic shift with $(S\bm p)_j=\bm p_{j+1}$ and difference operator\\
$H=\Hloc+\Hsh$ & wave Hamiltonian and its local/shift split\\
$\Delta t$, $M$, $T=M\Delta t$ & time step, number of time steps, final time\\
$K=2^m$, $s$ & number of segments and segment index (the $m$ most significant qubits)\\
$h_K=1/K$ & length of one segment (interpolation grid size)\\
$\alpha_s$, $\beta_s$ & offset and slope of the line on segment $s$\\
$\RW(\lambda)$ & coefficient rotation $\sum_j R_y^{(b)}(\lambda w_j)\otimes\ketbra{j}{j}$\\
$V$ & controlled increment $\ketbra00_b\otimes I+\ketbra11_b\otimes S^\dagger$\\
$\varepsilon_w$ & wave-speed error $\max_j|\widetilde w_j-w_j|$\\
\bottomrule
\end{tabular}
\end{table}

\subsection{Problem setup}

We begin with the scalar wave equation in conservative form,
\begin{equation}\label{eq:gen_conservative_wave}
  u_{tt}(\bm{x},t)
  = \nabla\cdot\bigl(w(\bm{x})^2\nabla u(\bm{x},t)\bigr).
\end{equation}
Here $u(\bm{x},t)$ is the wave field at position
$\bm{x}=(x_1,\ldots,x_d)$ and time $t\geq 0$. We take the spatial
domain to be $\Omega=[0,1]^d$ and impose periodic boundary conditions
in each coordinate, identifying opposite faces of the domain. The
coefficient $w(\bm{x})>0$ is the local wave speed. The extension to homogeneous Dirichlet boundary condition is straightforward.  It is independent
of time but can vary with position, as it does in a heterogeneous
medium. We write $a(\bm{x})=w(\bm{x})^2$ below.

The subscript $tt$ denotes the second partial derivative with respect
to time at fixed position. The gradient $\nabla u$ collects the spatial
derivatives of $u$, and the divergence of a vector field $\bm{F}$ sums
the derivative of each component along its own coordinate:
\[
  \nabla u=(\partial_{x_1}u,\ldots,\partial_{x_d}u)^{\mathsf T},
  \qquad
  \nabla\cdot\bm{F}=\sum_{k=1}^d \partial_{x_k}F_k .
\]
Each $\partial_{x_k}$ holds time and the other coordinates fixed.
In \cref{eq:gen_conservative_wave}, the divergence acts on the entire
product $w^2\nabla u$.

To pass to a system that is first order in time, denote the scalar
field $u$ by $p$ and introduce one auxiliary field $v_k$ for each
spatial direction. With $\bm{v}=(v_1,\ldots,v_d)^{\mathsf T}$, write
\begin{equation}\label{eq:gen_firstorder}
  p_t=\nabla\cdot(w\bm{v}), \qquad
  \bm{v}_t=w\nabla p .
\end{equation}
Differentiating the first equation in time and substituting the second
recovers \cref{eq:gen_conservative_wave} for $p$. The simulations take
$\bm{v}(\bm{x},0)=0$, so the prescribed initial profile
$p(\bm{x},0)$ starts at rest. In two dimensions, the scalar equation
reads $p_t=\partial_x(wv_x)+\partial_y(wv_y)$, which explains why the
two directional fields in \cref{sec:twod} couple to the same $p$.

Under periodic (or homogeneous) boundary conditions, integration by parts makes the two
spatial operators in \cref{eq:gen_firstorder} negative adjoints of one
another. Thus, in the component ordering $\psi=(\bm{v},p)^{\mathsf T}$,
the system has the form $\partial_t\psi=A\psi$ with $A^\dagger=-A$.
Setting $H=iA$ gives the Hamiltonian form $i\partial_t\psi=H\psi$, which makes the wave equation a natural target for quantum computing benchmarks.

\subsection{1D Problem}

On the periodic unit interval there is a single auxiliary field $v$,
and \cref{eq:gen_firstorder} reduces to
\begin{equation}\label{eq:firstorder}
  p_t=\partial_x(wv), \qquad v_t=w\,\partial_x p .
\end{equation}

We discretize \cref{eq:firstorder} on $N=2^n$ points $x_j=jh$ with spacing $h=1/N$. Let $\bm p$ and $\bm v$ be the vectors of the discretized $p$ and $v$ at the grid points. For the partial derivations in \cref{eq:firstorder}, we define,
\begin{equation}\label{eq:D}
  D\coloneqq\frac{S-I}{h},\qquad S\coloneqq\sum_{j=0}^{N-1}\ketbra{j}{j+1},
\end{equation}
with indices taken modulo $N$, so that
\begin{equation}
  (D\bm p)_j=\frac{\bm p_{j+1}-\bm p_j}{h},\qquad (-D^\dagger\bm v)_j=\frac{\bm v_j-\bm v_{j-1}}{h},
\end{equation}
yields the forward and backward difference operators. 

Meanwhile, the wave speed is sampled at the midpoints of the grid edges,
\begin{equation}\label{eq:wj}
  W=\operatorname{diag}(w_j),\qquad w_j=\sqrt{a\!\left(x_j+\tfrac h2\right)} .
\end{equation}
Thus, we obtain the semi-discrete system
\begin{equation}\label{eq:semidiscrete}
  \frac{d}{dt}\begin{pmatrix}\bm v\\ \bm p\end{pmatrix}=\begin{pmatrix}0 & WD\\ -D^\dagger W & 0\end{pmatrix}\begin{pmatrix}\bm v\\ \bm p\end{pmatrix}.
\end{equation}
Clearly the skew Hermitian structure on the right hand side is maintained, which conserves $\|\bm v\|^2+\|\bm p\|^2$ and gives $\partial_{tt}\bm p=-D^\dagger W^2D\bm p$~\cite{gustafsson1995}. 

Equivalently, the state $\psi=(\bm v,\bm p)$ evolves as $\frac{d}{dt}\psi=-iH\psi$ with the Hermitian Hamiltonian~\cite{costa2019}
\begin{equation}\label{eq:H}
  H=\begin{pmatrix}0 & iWD\\ -iD^\dagger W & 0\end{pmatrix}=\Hloc+\Hsh,
\end{equation}
\begin{equation}\label{eq:split}
  \Hloc=\frac1h\begin{pmatrix}0&-iW\\ iW&0\end{pmatrix}=\frac1h\,Y_b\otimes W,\qquad
  \Hsh=\frac1h\begin{pmatrix}0&iWS\\ -iS^\dagger W&0\end{pmatrix}.
\end{equation}
The qubit $b$ selects the component and the $n$ spatial qubits store the grid index. 

\subsection{Time integration: Strang splitting and the coefficient rotation}

We advance the solution with the second-order Strang splitting~\cite{strang1968} using $M$ steps of size $\Delta t=T/M$:
\begin{equation}\label{eq:strang}
  U(\Delta t)=e^{-i\Hloc\Delta t/2}\,e^{-i\Hsh\Delta t}\,e^{-i\Hloc\Delta t/2}.
\end{equation}

To simplify the local term, we define the coefficient rotation
\begin{equation}\label{eq:RW}
  \RW(\lambda)=\sum_{j=0}^{N-1}R_y^{(b)}(\lambda w_j)\otimes\ketbra{j}{j}=\exp\!\Bigl(-\tfrac{i\lambda}{2}\,Y_b\otimes W\Bigr),
  \qquad R_y(\theta)=e^{-i\theta Y/2}.
\end{equation}
Then the local half-step is exactly $e^{-i\Hloc\Delta t/2}=\RW(\Delta t/h)$, a rotation of the component qubit whose angle depends on the grid point. Indeed, since $W$ is diagonal, one has,
\begin{equation}
  e^{-i\Hloc t}=e^{-i(t/h)\,Y\otimes\sum_{j}w_j\ketbra{j}{j}}=\sum_{j=0}^{N-1}e^{-itw_jY/h}\otimes\ketbra{j}{j}
  =\sum_{j=0}^{N-1}R_y\!\left(\frac{2tw_j}{h}\right)\otimes\ketbra{j}{j}.
\end{equation}
The two algorithms of this paper differ in how they implement the shift factor $e^{-i\Hsh\Delta t}$. But both rely on coefficient rotations in \cref{eq:RW}.

Since $S$ is unitary, both parts of the Hamiltonian have the same norm, $\|\Hloc\|=\|\Hsh\|=\Lambda$ with $\Lambda=w_{\max}/h=Nw_{\max}$, where $w_{\max}=\max_jw_j$. The following lemma gives the number of Strang steps that guarantees a target accuracy; its proof is given in \cref{app:proofs}.

\begin{lemma}[Number of Strang steps]\label{lem:strang}
Let $U(\Delta t)$ be the Strang step of \cref{eq:strang} and let $M=T/\Delta t$ be the number of time steps. For any $\epsilon>0$,
\begin{equation}\label{eq:Msteps}
  M\ge\sqrt{\frac{(\Lambda T)^3}{2\epsilon}},\quad\text{i.e.,}\quad M=O\bigl(w_{\max}^{3/2}\,T^{3/2}N^{3/2}\epsilon^{-1/2}\bigr),
\end{equation}
guarantees $\bigl\|U(\Delta t)^M-e^{-iHT}\bigr\|\le\epsilon$.
\end{lemma}

The number of time steps in \cref{lem:strang} is derived from the operator norm, which is attained by the highest-frequency grid modes. It is not necessary that every initial state requires that many steps: smooth wave fields need far fewer, as \cref{sec:results} shows. Moreover, higher order product formula methods can be applied. We focus on the second order Strang splitting per step in the remaining part of the paper for the implementation of the Hamiltonian \cref{eq:split}. 

\smallskip 

\noindent{\emph{Limitation of QFT.}}
For a constant wave speed, $W=wI$ and every block of $H$ is a polynomial in $S$. Since the QFT diagonalizes $S$, it diagonalizes all blocks of $H$, and the evolution reduces to a QFT, a diagonal phase, and an inverse QFT~\cite{coppersmith1994,nielsen2010,draper2000}. This is the basis of spectral quantum solvers for constant coefficients. When the wave speed varies, $W$ is diagonal in the position basis while $S$ is diagonal in the Fourier basis, and $[W,S]\neq0$. In the Fourier basis, $W$ becomes a dense circulant matrix that couples all modes, so the QFT no longer diagonalizes $H$. Moreover, implementing $\RW(\lambda)$ exactly requires a uniformly controlled rotation with a different angle for every one of the $N$ basis states, which costs $O(2^n)=O(N)$ gates~\cite{mottonen2004}. Facing this challenge, we approximate the wave speed with a structure that can be encoded with polynomially many gates.

\section{Line-Segment Encoding of the Wave Speed}\label{sec:segments}

In this section, we describe how to approximate the wave speed by line segments and how to compile the resulting coefficient rotation exactly. We start with the approximation. Then, we give the circuit and its cost.

\subsection{The approximation}

We split the $n$ spatial qubits into the $m$ most significant (coarse) qubits and the $n-m$ least significant (fine) qubits. The coarse qubits select one of $K=2^m$ contiguous segments, each containing $N/K=2^{n-m}$ grid points:
\begin{equation}
  j=s\,2^{n-m}+\ell,\qquad 0\le s<K,\quad \ell=\sum_{i=0}^{n-m-1}2^i x_i\in\{0,\dots,2^{n-m}-1\}.
\end{equation}
On segment $s$, we approximate the wave speed by a line in the normalized coordinate $\ell/N$:
\begin{equation}\label{eq:line}
  w_j\approx\widetilde w_j=\alpha_s+\frac{\beta_s}{N}\sum_{i=0}^{n-m-1}2^i x_i .
\end{equation}
Each segment's parameters $(\alpha_s,\beta_s)$ are computed classically and independently, before the circuit is built. We obtain them by matching the first and the last points of the interval $[s/K,(s+1)/K]$, i.e., the line joins $w(s/K)$ and $w((s+1)/K)$:
\begin{equation}\label{eq:lsq}
  \alpha_s=w\!\left(\frac{s}{K}\right),\qquad
  \beta_s=K\left[w\!\left(\frac{s+1}{K}\right)-w\!\left(\frac{s}{K}\right)\right],
\end{equation}
where $w(\xi)$ is the continuous periodic wave speed with $w_j=w(j/N)$ (by \cref{eq:wj}, $w(\xi)=\sqrt{a(\xi+h/2)}$, the wave speed shifted by half a cell). Both end points are grid samples, $w(s/K)=w_{s2^{n-m}}$, so no extra evaluation of $w$ is needed, and neighboring segments share their end points, so $\widetilde w$ is a continuous piecewise-linear interpolant. A least-squares line through the samples of each segment can be used as well. Note that for $K=1$ the periodic interpolant is constant, and that $K=N$ recovers the exact wave speed. By \cref{lem:eps} and \cref{thm:sol} of \cref{sec:error}, the interpolation error decays as $h_K^2=1/K^2$ and the displacement error is proportional to it, so a target accuracy $\varepsilon$ is reached with $K=O(1/\sqrt{\varepsilon})$ segments.

\subsection{The circuit construction}

\Cref{fig:rotation}(a) shows the exact coefficient rotation: the angle $\lambda w_j$ depends on the full index $j$, so every one of the $N$ rotations is conditioned on all $n$ spatial qubits. Instead of conditioning on the full index $j$, we now condition only on qubits, as shown in \cref{fig:rotation}(b). Let $f_s$ be the Boolean flag that the coarse qubits equal $s$. We condition on $s$ to encode $\alpha_s$, and on $s$ and $x_i$ to encode $\beta_s2^i/N$, an angle that depends only on the single qubit $x_i$.

\begin{figure}[!t]
\centering

\begin{quantikz}[column sep=0.3cm, row sep={0.7cm,between origins}]
\lstick{$x_{n-1}$} & \octrl{4} & \octrl{4} & \octrl{4} & \midstick[5,brackets=none]{$\cdots$} & \ctrl{4} & \\
\lstick{$x_{n-2}$} & \ocontrol{} & \ocontrol{} & \ocontrol{} & & \control{} & \\
\setwiretype{n}\lstick{$\vdots$} & & & & & & \\
\lstick{$x_0$} & \ocontrol{} & \control{} & \ocontrol{} & & \control{} & \\
\lstick{$b$} & \gate{R_y(\lambda w_0)} & \gate{R_y(\lambda w_1)} & \gate{R_y(\lambda w_2)} & & \gate{R_y(\lambda w_{N-1})} &
\end{quantikz}
\par\bigskip
\textbf{(a)} Exact rotation: $N=2^n$ angles, each conditioned on all $n$ qubits\par\smallskip

\resizebox{\linewidth}{!}{\begin{quantikz}[column sep=0.25cm, row sep={0.75cm,between origins}]
\lstick{coarse $x_{n-m},\dots,x_{n-1}$} & \qwbundle{m} & \gate{X^{\bar s}}\gategroup[6,steps=7,style={dashed,rounded corners,inner xsep=2pt},label style={label position=above}]{repeat for each segment $s=0,\dots,K-1$} & \ctrl{5} & \ctrl{5} & \ctrl{5} & \midstick[5,brackets=none]{$\cdots$} & \ctrl{5} & \gate{X^{\bar s}} & & \\
\lstick{fine $x_{n-m-1}$} & & & & & & & \control{} & & & \\
\setwiretype{n}\lstick{$\vdots$} & & & & & & & & & & \\
\lstick{fine $x_1$} & & & & & \control{} & & & & & \\
\lstick{fine $x_0$} & & & & \control{} & & & & & & \\
\lstick{$b$} & & & \gate{R_y(\lambda\alpha_s)} & \gate{R_y\bigl(\lambda\beta_s\tfrac{2^0}{N}\bigr)} & \gate{R_y\bigl(\lambda\beta_s\tfrac{2^1}{N}\bigr)} & & \gate{R_y\bigl(\lambda\beta_s\tfrac{2^{n-m-1}}{N}\bigr)} & & &
\end{quantikz}} \par\smallskip
\textbf{(b)} Line-segment rotation: $K(n-m+1)$ angles, each conditioned on the $m$ coarse qubits and at most one fine qubit $x_i$\par\smallskip

\caption{Coefficient rotation $\RW(\lambda)$ on the component qubit $b$. (a) The exact rotation applies $R_y(\lambda w_j)$ conditioned on the full index $j$ (open and filled circles encode the bits of $j$), which needs $N$ fully controlled rotations and $O(N)$ gates. (b) The line-segment rotation $\RWt(\lambda)$. The $X^{\bar s}$ gates flip the coarse qubits whose bit in $s$ is $0$, so the control on the $m$ coarse qubits selects segment $s$. The offset $\alpha_s$ is encoded by one rotation conditioned on the segment, and the slope by $n-m$ rotations conditioned on the segment and on one fine qubit $x_i$ with angle $\lambda\beta_s2^i/N$. All rotations act on $b$ about the same axis, so their angles add to $\lambda\widetilde w_j$.}\label{fig:rotation}
\end{figure}

\begin{lemma}[Exact segment rotation]\label{lem:circuit}
For any real $\lambda$, the following factorization holds, 
\begin{equation}\label{eq:RWt}
  \RWt(\lambda)=\prod_{s=0}^{K-1}\Bigl[\Lambda_{f_s}R_y^{(b)}(\lambda\alpha_s)\prod_{i=0}^{n-m-1}\Lambda_{f_s\wedge x_i}R_y^{(b)}\bigl(\lambda\beta_s2^i/N\bigr)\Bigr],
\end{equation}
where $\Lambda_c R$ applies $R$ when the condition $c$ holds.
\end{lemma}
\begin{proof}
On a basis state $\ket{j}$, exactly one flag $f_s$ is active. All active gates rotate the same qubit $b$ about the same $Y$ axis, so their angles add: $\lambda\alpha_s+\sum_i\lambda\beta_s2^ix_i/N=\lambda\widetilde w_j$. By linearity, the identity holds on superpositions.
\end{proof}

To compute $f_s$, we apply $X$ to the coarse qubits whose bit in $s$ is $0$, so that ``coarse qubits $=s$'' becomes an AND of $m$ positive controls. For $m\ge2$ this AND is computed into a clean ancilla qubit with a chain of $m-1$ Toffoli gates and uncomputed after the rotations. Because the rotations use the flag and the coarse qubits only as controls, each Toffoli can be replaced by a relative-phase Toffoli with three CNOT gates and matched with its inverse~\cite{maslov2016}. A controlled $R_y$ uses two CNOT gates and a doubly controlled $R_y$ uses four CNOT gates without ancillas. The CNOT count of one coefficient rotation $\RWt(\lambda)$ is therefore
\begin{equation}\label{eq:GR}
  G_R(n,K)=\begin{cases}2n, & m=0,\\ K\,[2+4(n-1)], & m=1,\\ K\,[6(m-1)+2+4(n-m)], & m\ge2.\end{cases}
\end{equation}

In $G_R(n,K)$, each of the $K$ segments contributes three terms. The term $6(m-1)$ is the segment flag $f_s$, which takes $m-1$ Toffoli gates to compute and $m-1$ to uncompute, with $3$ CNOT gates per relative-phase Toffoli~\cite{maslov2016}. The term $2$ is the offset rotation $R_y^{(b)}(\lambda\alpha_s)$ controlled on $f_s$. The term $4(n-m)$ comes from the slope rotations $R_y^{(b)}(\lambda\beta_s2^i/N)$, one per fine qubit, each controlled on $f_s$ and $x_i$ with $4$ CNOT gates.

The circuit uses $K(n-m+1)$ controlled rotations and $O(Kn)$ CNOT gates, compared to $O(N)$ for the exact rotation. Throughout the paper, $K(n-m+1)$ counts only the controlled rotations. The circuit also computes and uncomputes one segment flag per segment, with $O(m)$ Toffoli gates each, which adds $O(Km)$ gates; the total gate count of one coefficient rotation is therefore $O(K(n-m+1)+Km)=O(Kn)$. For a fixed $K$, both counts are $O(n)$, and when $K$ grows, the flags make the CNOT count grow roughly linearly in $K$ even after the number of rotations saturates (\cref{fig:costK}). \Cref{sec:layout} shows how these rotations, all of which target $b$, are executed with linear depth on any hardware topology that contains a path of $2n$ qubits.

\section{Algorithm 1: Carry-Based Compilation with $O(Kn^2)$ Gates}\label{sec:alg1}

In this section, we describe the first algorithm. It keeps the binary structure of the shift operator and decomposes it into $n$ carry terms, each of which receives its own coefficient rotation.

\subsection{Carry decomposition of the shift operator}

The shift $S=\sum_j\ketbra{j}{j+1}$ maps $\ket{j+1}$ to $\ket{j}$, i.e., it decrements the index. Decrementing $j$ flips the trailing zeros of $j$ and the first one above them (the borrow chain). For $0\le r\le n-2$, define the borrow projector $Q_r=\bigl(\prod_{\ell<r}P_0^{(\ell)}\bigr)P_1^{(r)}$, which checks $x_0=\dots=x_{r-1}=0$ and $x_r=1$, and the wraparound projector $Q_{n-1}=\prod_{\ell<n-1}P_0^{(\ell)}$, where $P_0^{(\ell)}$ and $P_1^{(\ell)}$ project qubit $x_\ell$ onto $0$ and $1$. With the prefix flip $F_r=\prod_{i=0}^{r}X_i$,
\begin{equation}
  S=\sum_{r=0}^{n-1}C_r,\qquad C_r=F_rQ_r .
\end{equation}
Substituting into \cref{eq:split} gives $\Hsh=\sum_{r=0}^{n-1}H_r$ with
\begin{equation}
  H_r=\frac1h\begin{pmatrix}0&iWC_r\\ -iC_r^\dagger W&0\end{pmatrix}.
\end{equation}

Since the projectors $Q_r$ are mutually orthogonal, $H_rH_{r'}=0$ for $r\ne r'$. Hence the carry terms commute and the shift factor is an exact product, $e^{-i\Hsh\Delta t}=\prod_{r}e^{-iH_r\Delta t}$.

\subsection{The circuit for one carry term}
 
Let
\begin{equation}
  V_r=\ketbra00_b\otimes F_r+\ketbra11_b\otimes I
\end{equation}
be the component-controlled prefix flip: it applies $F_r=\prod_{i=0}^{r}X_i$, which flips the first $r+1$ spatial qubits, when $b=0$ and leaves the spatial register unchanged when $b=1$. Also, let $W_r=F_rWF_r$ be the wave-speed matrix read after the prefix flip. A direct block multiplication gives
\begin{equation}
  V_r^\dagger H_rV_r=-\frac1h\,Y_b\otimes W_rQ_r,
\end{equation}
and therefore
\begin{equation}\label{eq:carry}
  e^{-iH_r\Delta t}=V_r\,\bigl[\Lambda_{Q_r}\mathcal R_{W_r}(-2\Delta t/h)\bigr]\,V_r^\dagger .
\end{equation}
Here, $\Lambda_{Q_r}$ denotes a control on the carry condition $Q_r$, so that the coefficient rotation is applied only when the condition is satisfied, and
\begin{equation}
  \mathcal R_{W_r}(\lambda)=\sum_{k=0}^{N-1}R_y^{(b)}\bigl(\lambda w_{F_r(k)}\bigr)\otimes\ketbra{k}{k},
\end{equation}
where $w_{F_r(k)}$ is the wave speed at the position obtained by applying the prefix flip to the index $k$. For example, when $Q_r=1$, i.e., $x_0=\dots=x_{r-1}=0$ and $x_r=1$, the prefix flip simply decrements the index, $F_r(k)=(k-1)\bmod N$, and in turn $w_{F_r(k)}=w_{(k-1)\bmod N}$; the modulo matters only for $k=0$, which is mapped to $N-1$.
 
To implement the carry condition, we use a carry spine of $n$ ancilla qubits initialized to $\ket0^{\otimes n}$. The operation $\textsc{flag}_r$ reversibly computes the predicate $Q_r$ of \cref{sec:alg1} into the spine qubit $c_r$, using the other spine qubits as intermediate storage. For $r<n-1$, the predicate is true when $x_0,\dots,x_{r-1}$ are all zero and $x_r=1$; for the wraparound class $r=n-1$, it is true when $x_0,\dots,x_{n-2}$ are all zero. It is computed as the AND chain of the complemented bits, i.e., the carry predicate conjugated by $X$ gates. The inverse operation $\textsc{flag}_r^\dagger$ reverses this computation and restores the spine to $\ket0^{\otimes n}$.
 
\begin{figure}[!t]
\centering
\resizebox{\linewidth}{!}{%
\begin{quantikz}[column sep=0.22cm, row sep={0.8cm,between origins}]
\lstick{$b$} & \gate[3]{\RWt\!\bigl(\tfrac{\Delta t}{h}\bigr)} & \octrl{1}\gategroup[3,steps=5,style={dashed,rounded corners,inner xsep=3pt},label style={label position=above}]{repeat for each carry class $r=0,\dots,n-1$} & & \gate[2]{\mathcal R_{\widetilde W_r}\!\bigl(-\tfrac{2\Delta t}{h}\bigr)} & & \octrl{1} & \gate[3]{\RWt\!\bigl(\tfrac{\Delta t}{h}\bigr)} & \\
\lstick{$x_0,\dots,x_{n-1}$} & \qwbundle{n} & \gate{F_r} & \gate[2]{\textsc{flag}_r} & & \gate[2]{\textsc{flag}_r^\dagger} & \gate{F_r} & & \\
\lstick{carry spine $\ket{0}^{\otimes n}$} & \qwbundle{n} & & & \ctrl{-1}\wire[l][1]["c_r"{above,pos=0.3}]{a} & & & & \rstick{$\ket{0}^{\otimes n}$}
\end{quantikz}}
\caption{One time step of Algorithm~1. The first and last boxes are the local half-steps. Inside the dashed box, the open-controlled prefix flip $V_r$ applies $F_r=X_0\cdots X_r$ when $b=0$, $\textsc{flag}_r$ reversibly computes the carry condition $Q_r$ into the spine qubit $c_r$ with $O(r)$ CNOT and Toffoli gates, using the remaining spine qubits as intermediate storage, and the coefficient rotation $\mathcal R_{\widetilde W_r}(-2\Delta t/h)$ of \cref{fig:rotation}(b), with $c_r$ as an extra control, rotates $b$; the flag and the prefix flip are then uncomputed. The block is repeated for the $n$ carry classes, so a time step contains $n+2$ coefficient rotations, which gives the $(n+2)K(n-m+1)$ controlled rotations of \cref{thm:alg1}.}
\label{fig:alg1circuit}
\end{figure}
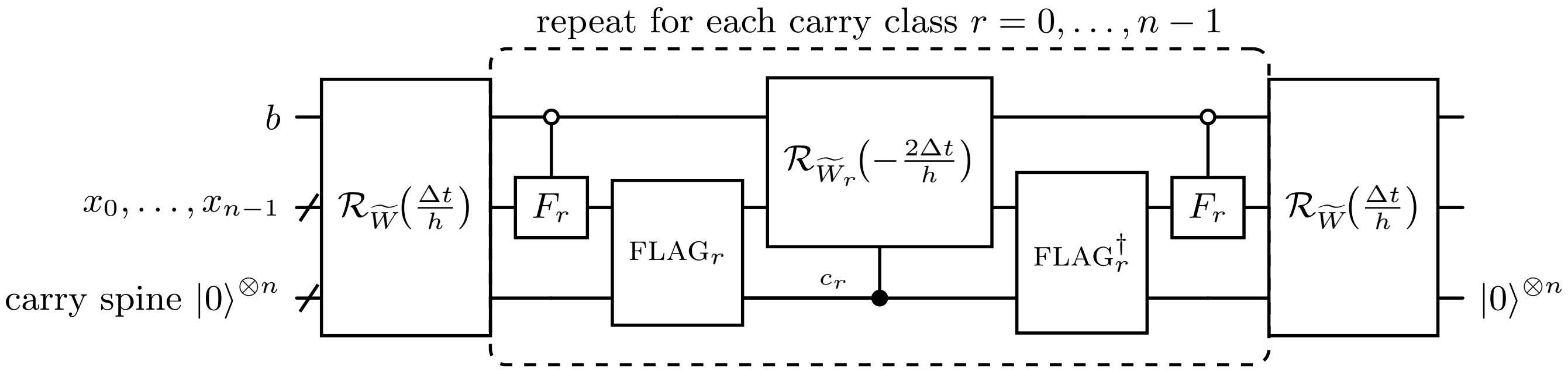

The prefix flip and the carry flag are computed with chains of CNOT and Toffoli gates along the spine, so each costs $O(r)$ gates. The coefficient rotation $\mathcal R_{W_r}$ is replaced by its line-segment approximation of \cref{lem:circuit}, with the carry flag $c_r$ as one more control.  
We therefore use the lines joining the interval end points of the shifted samples $w_{k-1}$, which are the same for every carry class. This rotation requires $K(n-m+1)$ controlled rotations. \Cref{fig:alg1circuit} shows the circuit of one time step and \cref{alg:alg1} summarizes the procedure.
 
\begin{algorithm}[!t]
\caption{Carry-based time step for the variable-speed wave equation}\label{alg:alg1}
\begin{algorithmic}[1]
\Require spatial qubits $n$, segments $K=2^m$, time step $\Delta t$, wave-speed samples $w_j$
\State Classically compute $(\alpha_s,\beta_s)$ for $w_j$ and for the shifted samples $w_{j-1}$ (\cref{eq:lsq})
\State Apply $\RWt(\Delta t/h)$ \Comment{local half-step}
\For{$r=0$ \textbf{to} $n-1$} \Comment{carry classes}
  \State Apply $V_r$ (flip $x_0,\dots,x_r$ when $b=0$)
  \State Compute the carry flag $c_r\gets Q_r$ on the carry spine using $\textsc{flag}_r$
  \State Apply $\mathcal R_{\widetilde W_r}(-2\Delta t/h)$ controlled on $c_r$ \Comment{$K(n-m+1)$ rotations}
  \State Uncompute $c_r$ using $\textsc{flag}_r^\dagger$ and apply $V_r^\dagger$
\EndFor
\State Apply $\RWt(\Delta t/h)$ \Comment{local half-step}
\end{algorithmic}
\end{algorithm}
 
\begin{theorem}[Cost of Algorithm 1]\label{thm:alg1}
One time step of \cref{alg:alg1} uses $n+2$ coefficient rotations, i.e., $(n+2)K(n-m+1)$ controlled rotations, $(n+2)K$ segment flags, each computed and uncomputed with $O(m)$ Toffoli gates, plus $O(n^2)$ gates for the prefix flips and carry flags, on $2n+1$ qubits (one more when $K=N$). Its gate count is $O(Kn(n-m+1)+Knm+n^2)=O(Kn^2)$, which is $O(n^2)$ for a fixed $K$.
\end{theorem}
\begin{proof}
Each of the $n$ carry terms uses one coefficient rotation with $K(n-m+1)$ controlled rotations (\cref{lem:circuit}), and the two local half-steps use two more. The prefix flip and carry flag of term $r$ use $O(r)$ gates, which sum to $O(n^2)$. Each coefficient rotation also computes and uncomputes $K$ segment flags with $O(m)$ Toffoli gates each, which adds $O(Km)$ gates per rotation and $O(Knm)$ gates per step. Since $K(n-m+1)+Km=K(n+1)$, the total is $O(Kn^2)$.
\end{proof}

\section{Algorithm 2: Shift-Conjugated Compilation with $O(Kn)$ Gates}\label{sec:alg2}

In this section, we describe the second algorithm. Algorithm~1 repeats the coefficient rotation for each of the $n$ carry classes, which is the source of its quadratic cost. We show that the entire shift Hamiltonian is unitarily equivalent to the local Hamiltonian, so a single coefficient rotation suffices. We first give this exact factorization and the resulting time step. Then, we give linear-depth circuits for its two building blocks, the controlled shift and the coefficient rotation, with nearest-neighbor gates only. Finally, we state the cost of the algorithm.

\subsection{\texorpdfstring{Exact factorization of the shift block}{Exact factorization of the shift block and the complete time step}}

Introduce the component-controlled increment and its adjoint, the component-controlled decrement,
\begin{equation}
  V=\ketbra00_b\otimes I+\ketbra11_b\otimes S^\dagger=\INC,\qquad V^\dagger=\DEC ,
\end{equation}
where $S^\dagger=\sum_j\ketbra{j+1}{j}$ increments the spatial index.

\begin{theorem}[One coefficient rotation per shift block]\label{thm:conj}
For any real diagonal $W$, $\Hsh=-V\Hloc V^\dagger$, and therefore
\begin{equation}\label{eq:fullshift}
  e^{-i\Hsh\Delta t}=V\,\RW(-2\Delta t/h)\,V^\dagger .
\end{equation}
\end{theorem}
\begin{proof}
Block multiplication gives
\[
  V(Y_b\otimes W)V^\dagger=\begin{pmatrix}I&0\\0&S^\dagger\end{pmatrix}\begin{pmatrix}0&-iW\\ iW&0\end{pmatrix}\begin{pmatrix}I&0\\0&S\end{pmatrix}=\begin{pmatrix}0&-iWS\\ iS^\dagger W&0\end{pmatrix}=-h\,\Hsh .
\]
Exponentiating, $e^{-i\Hsh\Delta t}=V e^{i\Hloc\Delta t}V^\dagger=V\RW(-2\Delta t/h)V^\dagger$ by \cref{eq:RW}.
\end{proof}

The identity has a simple interpretation. The shift Hamiltonian couples the pair $\ket{0,j}$ and $\ket{1,j+1}$ with weight $w_j/h$. The controlled decrement $V^\dagger$ maps this pair to $\ket{0,j}$ and $\ket{1,j}$, which share the same spatial label, so a single rotation of $b$ with angle proportional to $w_j$ acts on both. The controlled increment $V$ then returns the second component to its location. No approximation is introduced in this step; smoothness of $w$ is needed only to compress the rotation.

\begin{figure}[!t]
\centering
\begin{quantikz}[column sep=0.25cm, row sep={0.75cm,between origins}]
\lstick{$b$} & \gate[3]{\RWt\!\bigl(\tfrac{\Delta t}{h}\bigr)} & \gate[3]{\DEC} & \gate[3]{\RWt\!\bigl(-\tfrac{2\Delta t}{h}\bigr)} & \gate[3]{\INC} & \gate[3]{\RWt\!\bigl(\tfrac{\Delta t}{h}\bigr)} & \\
\lstick{$x_0,\dots,x_{n-1}$} & \qwbundle{n} & & & & & \\
\lstick{ancilla $\ket{0}^{\otimes(n-1)}$} & \qwbundle{n-1} & & & & & \rstick{$\ket{0}^{\otimes(n-1)}$}
\end{quantikz}
\caption{One time step of Algorithm~2. The first and last boxes are the local half-steps; the middle three boxes implement the entire shift factor $e^{-i\Hsh\Delta t}$ with a single coefficient rotation (\cref{thm:conj}). Read from left to right, the boxes apply the factors of \cref{eq:step2} from right to left. Every box returns the ancilla qubits to $\ket0$.}\label{fig:circuit}
\end{figure}
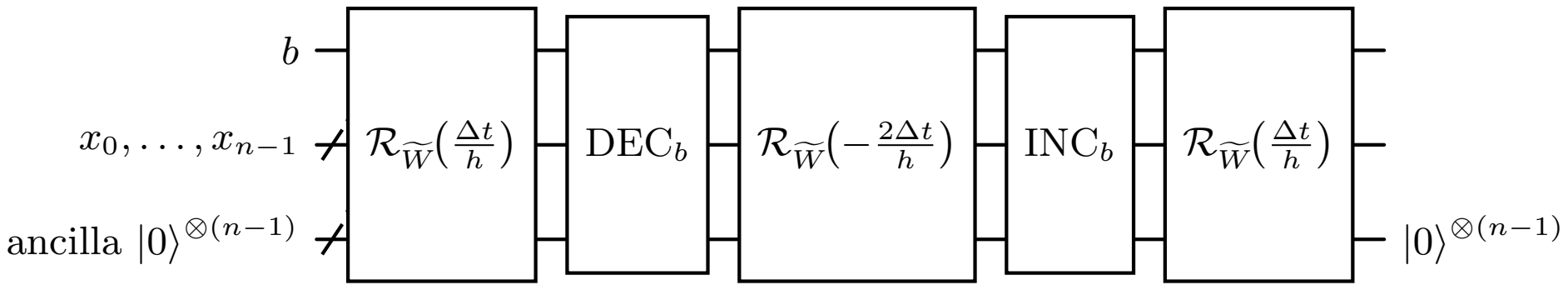

Combining \cref{eq:strang,eq:RW,eq:fullshift} and replacing $W$ by the same approximation $\widetilde W$ everywhere gives
\begin{equation}\label{eq:step2}
  \widetilde U(\Delta t)=\RWt(\Delta t/h)\;V\;\RWt(-2\Delta t/h)\;V^\dagger\;\RWt(\Delta t/h).
\end{equation}
\Cref{fig:circuit} shows the circuit and \cref{alg:alg2} gives the schedule. For $M$ consecutive steps, adjacent local half-steps merge exactly, $\RWt(\Delta t/h)\RWt(\Delta t/h)=\RWt(2\Delta t/h)$, so $M$ steps use $2M$ controlled shifts and $2M+1$ coefficient rotations. Both building blocks use a register of $n-1$ ancilla qubits, initialized to $\ket0$ and returned to $\ket0$ by every block.

\begin{algorithm}[!t]
\caption{Shift-conjugated time stepping for the variable-speed wave equation}\label{alg:alg2}
\begin{algorithmic}[1]
\Require spatial qubits $n$, $n-1$ ancilla qubits in $\ket0$, segments $K=2^m$, time step $\Delta t$, steps $M$, wave-speed samples $w_j$
\State Classically compute $(\alpha_s,\beta_s)$, $s=0,\dots,K-1$ \Comment{\cref{eq:lsq}}
\State Prepare $\ket{\psi(0)}$
\State Apply $\RWt(\Delta t/h)$
\For{$t=1$ \textbf{to} $M$}
  \State Apply $\DEC=V^\dagger$ \Comment{$7n-6$ CNOT}
  \State Apply $\RWt(-2\Delta t/h)$ \Comment{$K(n-m+1)$ rotations}
  \State Apply $\INC=V$
  \State \textbf{if} $t<M$ \textbf{then} apply $\RWt(2\Delta t/h)$ \textbf{else} apply $\RWt(\Delta t/h)$
\EndFor
\State \Return $\ket{\psi(T)}$
\Statex
\Procedure{$\RWt$}{$\lambda$}
  \For{$s=0$ \textbf{to} $K-1$}
    \State Apply $X$ to the coarse qubits whose bit in $s$ is $0$ and compute the flag $f_s$ into an ancilla
    \State Apply $R_y^{(b)}(\lambda\alpha_s)$ controlled on $f_s$
    \State \textbf{for} $i=0$ \textbf{to} $n-m-1$: apply $R_y^{(b)}(\lambda\beta_s2^i/N)$ controlled on $f_s$ and $x_i$
    \State Uncompute $f_s$ and undo the $X$ gates
  \EndFor
\EndProcedure
\end{algorithmic}
\end{algorithm}

\subsection{\texorpdfstring{Linear-depth implementations}{Linear-depth implementation}}\label{sec:layout}

The two building blocks of \cref{eq:step2} are the controlled shift $V$ and the coefficient rotation $\RWt$. Their logical gate counts are linear in $n$, but on hardware with sparse connectivity, such as a square lattice, a gate between distant qubits must be routed with SWAP gates, and routing every interaction independently can turn a linear logical circuit into a quadratic one. We avoid this with one layout shared by both blocks. We place $b$ and the $n-1$ ancilla qubits on a line, $b=a_0,a_1,\dots,a_{n-1}$, which we call the \emph{ancilla spine}, and attach each spatial qubit $x_k$ to the spine qubit $a_k$. On a square lattice, the spatial qubits and the spine occupy two neighboring rows. In both blocks, information moves along the spine one position per stage, and every gate acts on neighboring qubits.

\subsubsection{The controlled shift}

\begin{figure}[!t]
\centering
\tikzset{q/.style={circle,draw,fill=gray!10,minimum size=9mm,inner sep=0pt,font=\scriptsize},
         s/.style={circle,draw,fill=gray!30,minimum size=9mm,inner sep=0pt,font=\scriptsize},
         d/.style={font=\small},
         lab/.style={font=\scriptsize,below=1pt},
         hl/.style={rounded corners=4pt,fill=black!7,draw=black!50,dashed}}
\begin{tikzpicture}[x=1.3cm,y=1cm]
  \draw[hl] (2.6,-0.6) -- (2.6,2.1) -- (3.4,2.1) -- (3.4,0.6) -- (4.42,0.6) -- (4.42,-0.6) -- cycle;
  \node[q] (x0) at (0,1.5) {$x_0$};  \node[q] (x1) at (1,1.5) {$x_1$};
  \node[d] at (2,1.5) {$\cdots$};
  \node[q] (xk) at (3,1.5) {$x_k$};  \node[q] (xk1) at (4,1.5) {$x_{k+1}$};
  \node[d] at (5,1.5) {$\cdots$};
  \node[q] (xn) at (6,1.5) {$x_{n-1}$};
  \node[s] (a0) at (0,0) {$b$};  \node[s] (a1) at (1,0) {$a_1$};
  \node[d] (ad1) at (2,0) {$\cdots$};
  \node[s] (ak) at (3,0) {$a_k$};  \node[s] (ak1) at (4,0) {$a_{k+1}$};
  \node[d] (ad2) at (5,0) {$\cdots$};
  \node[s] (an) at (6,0) {$a_{n-1}$};
  \foreach \u/\v in {x0/a0,x1/a1,xk/ak,xk1/ak1,xn/an} \draw[thick] (\u)--(\v);
  \draw[very thick] (a0)--(a1)--(ad1)--(ak)--(ak1)--(ad2)--(an);
  \node[font=\footnotesize] at (3.5,-1.0) {$\mathrm{CCX}(a_k,x_k;a_{k+1})$,\quad $\mathrm{CX}(a_k;x_k)$};
  \draw[->,thick] (0,-1.55) -- node[below,font=\footnotesize]{carry advances one spine qubit per stage: $2(n-1)$ stages of constant depth} (6,-1.55);
\end{tikzpicture}
\caption{Controlled increment $\INC$ on the layout of a square lattice: the spatial qubits $x_0,\dots,x_{n-1}$ occupy one row and the ancilla spine $b=a_0,a_1,\dots,a_{n-1}$ the neighboring row, with each $x_k$ attached to $a_k$. Stage $k$ acts only on the shaded qubits $x_k$, $a_k$, $a_{k+1}$, so the carry moves along the spine with nearest-neighbor gates.}\label{fig:layout}
\end{figure}
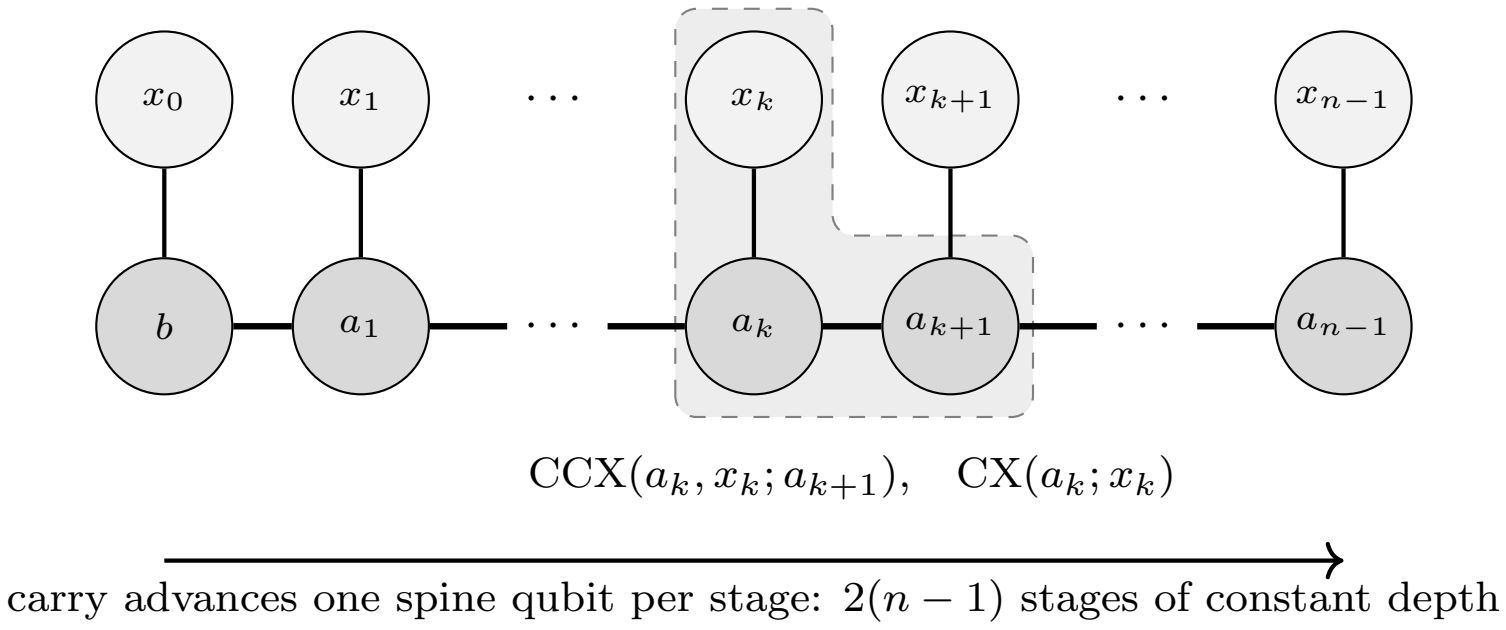

To implement $V=\ketbra00_b\otimes I+\ketbra11_b\otimes S^\dagger$, we condition on $b$: if $b=1$, we apply $S^\dagger$, which maps $\ket{j}$ to $\ket{j+1\bmod N}$; if $b=0$, we do nothing. Adding one flips bit $x_k$ exactly when $b=1$ and all lower bits are one, so we need
\begin{equation}\label{eq:incbits}
  x_k'=x_k\oplus\Bigl(b\wedge\bigwedge_{i=0}^{k-1}x_i\Bigr),\qquad k=0,\dots,n-1 .
\end{equation}
We decompose this chain into a sequence of simple AND gates stored on the ancilla spine,
\begin{equation}\label{eq:andchain}
  a_0=b,\qquad a_{k+1}=a_k\wedge x_k,\qquad k=0,\dots,n-2,
\end{equation}
so that $a_k=b\wedge\bigwedge_{i<k}x_i$ is the carry into bit $k$ and \cref{eq:incbits} becomes $x_k'=x_k\oplus a_k$. Each AND is one Toffoli gate $\mathrm{CCX}(a_k,x_k;a_{k+1})$. \Cref{fig:layout} shows the layout. We first compute all carries with $\mathrm{CCX}(a_k,x_k;a_{k+1})$ for $k=0,\dots,n-2$, then flip $x_{n-1}$ with $\mathrm{CX}(a_{n-1};x_{n-1})$, and finally, for $k=n-2,\dots,0$, erase $a_{k+1}$ with $\mathrm{CCX}(a_k,x_k;a_{k+1})$ before flipping $x_k$ with $\mathrm{CX}(a_k;x_k)$. Erasing before flipping uses the original values of $x_k$ and $a_k$, so every ancilla qubit returns to zero. Because each Toffoli is matched with its inverse, it can be replaced by a relative-phase Toffoli with three CNOT gates~\cite{maslov2016}, and $V$ uses $7n-6$ CNOT gates. The controlled decrement $\DEC=V^\dagger$ is its inverse.

\subsubsection{Nearest-neighbor coefficient rotations}
 
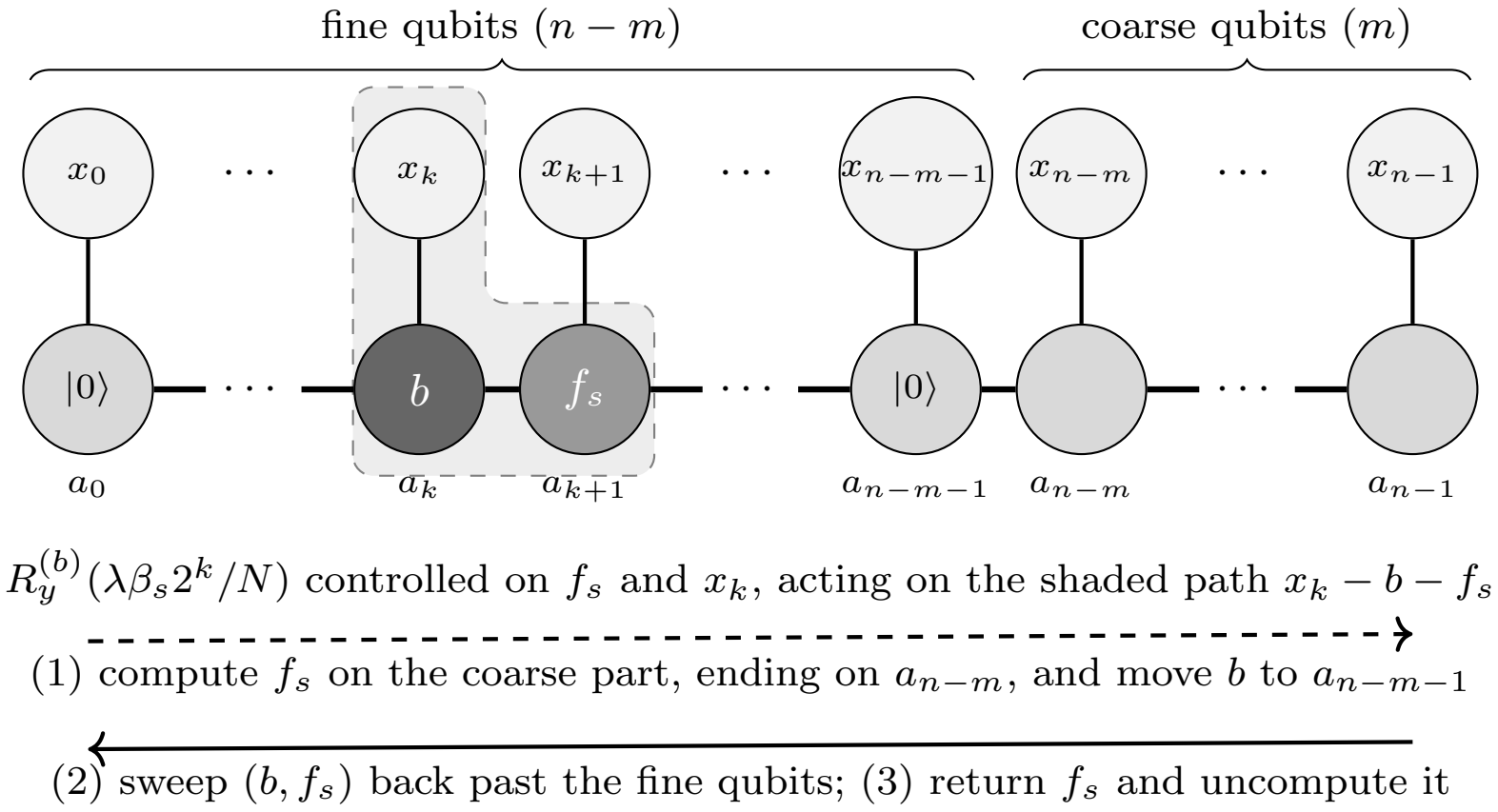
\begin{figure}[!t]
\centering
\tikzset{q/.style={circle,draw,fill=gray!10,minimum size=9mm,inner sep=0pt,font=\scriptsize},
         s/.style={circle,draw,fill=gray!30,minimum size=9mm,inner sep=0pt,font=\scriptsize},
         d/.style={font=\small},
         lab/.style={font=\scriptsize,below=1pt},
         hl/.style={rounded corners=4pt,fill=black!7,draw=black!50,dashed}}
\begin{tikzpicture}[x=1.15cm,y=1cm]
  \draw[hl] (1.6,-0.6) -- (1.6,2.1) -- (2.4,2.1) -- (2.4,0.6) -- (3.42,0.6) -- (3.42,-0.6) -- cycle;
  \node[q] (x0) at (0,1.5) {$x_0$};
  \node[d] at (1,1.5) {$\cdots$};
  \node[q] (xk) at (2,1.5) {$x_k$};
  \node[q] (xk1) at (3,1.5) {$x_{k+1}$};
  \node[d] at (4,1.5) {$\cdots$};
  \node[q] (xf) at (5,1.5) {$x_{n-m-1}$};
  \node[q] (xc) at (6,1.5) {$x_{n-m}$};
  \node[d] at (7,1.5) {$\cdots$};
  \node[q] (xn) at (8,1.5) {$x_{n-1}$};
  \node[s] (s0) at (0,0) {$\ket0$};
  \node[d] (sd1) at (1,0) {$\cdots$};
  \node[s,fill=black!60,text=white] (sk) at (2,0) {\small$b$};
  \node[s,fill=black!40,text=white] (sk1) at (3,0) {\small$f_s$};
  \node[d] (sd2) at (4,0) {$\cdots$};
  \node[s] (sf) at (5,0) {$\ket0$};
  \node[s] (sc) at (6,0) {};
  \node[d] (sd3) at (7,0) {$\cdots$};
  \node[s] (sn) at (8,0) {};
  \foreach \u/\v in {x0/s0,xk/sk,xk1/sk1,xf/sf,xc/sc,xn/sn} \draw[thick] (\u)--(\v);
  \draw[very thick] (s0)--(sd1)--(sk)--(sk1)--(sd2)--(sf)--(sc)--(sd3)--(sn);
  \node[lab] at (s0.south) {$a_0$};  \node[lab] at (sk.south) {$a_k$};  \node[lab] at (sk1.south) {$a_{k+1}$};
  \node[lab] at (sf.south) {$a_{n-m-1}$};  \node[lab] at (sc.south) {$a_{n-m}$};  \node[lab] at (sn.south) {$a_{n-1}$};
  \draw[decorate,decoration={brace,amplitude=4pt}] (-0.35,2.15) -- node[above=3pt,font=\footnotesize]{fine qubits ($n-m$)} (5.35,2.15);
  \draw[decorate,decoration={brace,amplitude=4pt}] (5.65,2.15) -- node[above=3pt,font=\footnotesize]{coarse qubits ($m$)} (8.35,2.15);
  \node[font=\footnotesize] at (4,-1.3) {$R_y^{(b)}(\lambda\beta_s2^k/N)$ controlled on $f_s$ and $x_k$, acting on the shaded path $x_k-b-f_s$};
  \draw[->,thick,dashed] (0,-1.75) -- node[below,font=\footnotesize]{(1) compute $f_s$ on the coarse part, ending on $a_{n-m}$, and move $b$ to $a_{n-m-1}$} (8,-1.7);
  \draw[<-,thick] (0,-2.5) -- node[below,font=\footnotesize]{(2) sweep $(b,f_s)$ back past the fine qubits; (3) return $f_s$ and uncompute it} (8,-2.45);
\end{tikzpicture}
\caption{Coefficient rotation $\RWt(\lambda)$ on the square-lattice layout of \cref{fig:layout}: snapshot during the sweep. $b$ occupies $a_k$ next to $x_k$ and the flag $f_s$ occupies $a_{k+1}$, so each slope rotation acts on three neighboring qubits. The unlabeled spine qubits next to the coarse qubits hold the intermediate ANDs of the flag, and $b$ ends the sweep back on $a_0$.}\label{fig:layoutrot}
\end{figure}

We need to implement
\begin{equation}
  \RWt(\lambda)=\sum_{j=0}^{N-1}R_y^{(b)}(\lambda\widetilde w_j)\otimes\ketbra{j}{j},
\end{equation}
which, by \cref{lem:circuit}, is a product of rotations of $b$: for each segment $s$, one rotation by $\lambda\alpha_s$ controlled on the segment flag $f_s$, and one rotation by $\lambda\beta_s2^k/N$ controlled on $f_s$ and the fine qubit $x_k$, for $k=0,\dots,n-m-1$. All of these rotations act on $b$, but their controls are spread over the whole register, so applying them directly needs long-range interactions. We avoid this by using the ancilla spine for two purposes simultaneously: (1) computing the flag $f_s$ through a cascade of Toffoli gates, starting from the most significant coarse bit, and (2) moving $b$ along the spine until it is adjacent to the completed flag and then to each fine qubit in turn. 
For each segment $s$, the procedure has three stages, illustrated in \cref{fig:layoutrot}.
\begin{enumerate}
  \item \emph{Flag computation and movement of $b$.} After the $X$ gates that select segment $s$, the flag is
  \[
    f_s=\bigwedge_{k=n-m}^{n-1}x_k .
  \]
  We first copy $x_{n-1}$ into its neighbor $a_{n-1}$, so that the running AND is on the spine, and then compute the remaining ANDs with
  \[
    \mathrm{CCX}(a_{k+1},x_k;a_k),\qquad k=n-2,\dots,n-m .
  \]
  Each Toffoli acts on three adjacent qubits, with the target $a_k$ between its two controls. The flag is therefore accumulated from right to left and ends on $a_{n-m}$. Meanwhile, $b$ moves from $a_0$ to $a_{n-m-1}$, next to the completed flag.
  \item \emph{Controlled-rotation sweep.} We apply the offset rotation $R_y^{(b)}(\lambda\alpha_s)$, controlled by $f_s$, on the neighboring pair $(b,f_s)$. We then sweep $b$ and $f_s$ together from right to left across the fine qubits. When $b$ is on $a_k$ and $f_s$ on $a_{k+1}$, the three qubits form the nearest-neighbor path $x_k-b-f_s$, and we apply
  \[
    R_y^{(b)}\!\left(\frac{\lambda\beta_s2^k}{N}\right)\ \text{controlled by } f_s \text{ and } x_k,
  \]
  with four nearest-neighbor CNOT gates. Then $b$ moves to $a_{k-1}$ and $f_s$ to $a_k$. Thus, each fine-qubit contribution is applied locally, without long-range interactions.
  \item \emph{Return and uncomputation.} The sweep ends with $b$ on $a_0$. We move the flag back to $a_{n-m}$, uncompute the AND chain, and undo the $X$ gates, which restores all ancilla qubits to $\ket0$.
\end{enumerate}
Each movement and each rotation stage uses a constant number of nearest-neighbor gates, so one segment requires $O(n)$ depth, and the $K$ segments give $O(Kn)$ depth, which is $O(n)$ for a fixed $K$. For $K=1$ there is no flag: $b$ moves along the spine and back and applies $R_y^{(b)}(\lambda\beta2^k/N)$, controlled on $x_k$, when it sits on $a_k$. Counting the CNOT gates of the three stages gives
\begin{equation}\label{eq:GRnn}
  G_R^{\mathrm{NN}}(n,K)=\begin{cases}6n-4, & m=0,\\ K\,(12n-6m-10), & 1\le m\le n-1.\end{cases}
\end{equation}

The count in \cref{eq:GRnn} follows from the three stages. For each segment, the flag costs $2+6(m-1)$ CNOT gates: one CNOT copies $x_{n-1}$ onto the spine and $m-1$ relative-phase Toffoli gates of $3$ CNOT gates each compute the AND chain, and the same gates uncompute it. The rotations cost $2+4(n-m)$ CNOT gates: $2$ for the offset and $4$ for each of the $n-m$ slope rotations. Each move into a neighboring ancilla qubit in $\ket0$ costs $2$ CNOT gates, and there are $4(n-m-1)$ moves: $n-m-1$ to bring $b$ next to the flag, $2(n-m-1)$ to sweep $b$ and $f_s$ past the fine qubits, and $n-m-1$ to return the flag. Altogether, one segment uses $2+6(m-1)+2+4(n-m)+8(n-m-1)=12n-6m-10$ CNOT gates, and the $K$ segments give \cref{eq:GRnn}.

\begin{theorem}[Linear cost on general hardware topology]\label{thm:nn}
A single Strang step \cref{eq:step2} of Algorithm~2 can be implemented with $O(Kn)$ gates and $O(Kn)$ depth using nearest-neighbor two-qubit gates only, on any hardware topology that contains a path of $2n$ qubits.
\end{theorem}

\begin{proof}
Both building blocks of the step use only local interactions. In the controlled shift $V$, stage $k$ acts only on $x_k$, $a_k$, and $a_{k+1}$ (\cref{fig:layout}). In the coefficient rotation $\RWt$, the flag is accumulated along the spine and the pair $(b,f_s)$ is moved past the fine qubits, so each stage acts only on $x_k$, $b$, and $f_s$ (\cref{fig:layoutrot}). Each stage therefore uses a constant number of gates between neighboring qubits. $V$ has $O(n)$ stages and $\RWt$ has $O(Kn)$ stages: for each of the $K$ segments, $O(m)$ stages compute and uncompute the flag, $n-m$ stages apply the controlled rotations, and $O(n)$ stages move $b$ and $f_s$, so the step has $O(Kn)$ depth and $O(Kn)$ gates, which is $O(n)$ for a fixed $K$. Each block returns the ancilla qubits to $\ket0$, so the blocks can be applied one after another on the same qubits.

On a line of $2n$ qubits, we interleave the two registers as $b,a_0,x_0,a_1,x_1,\dots,a_{n-1},x_{n-1}$, so each stage acts on at most three consecutive qubits. On both the square-lattice layout of \cref{fig:layout} and the line, the number of gates per stage is a constant, and only this constant depends on the topology as we quantify in Section~\ref{sec:reshw}.
\end{proof}

\begin{corollary}\label{cor:qft}
For a fixed number of segments, one complete time step of Algorithm~2 uses $O(n)$ gates. An exact QFT on $n$ qubits uses $\Theta(n^2)$ controlled-phase gates in its standard form~\cite{nielsen2010}, and the best known approximate QFT circuits, with or without ancilla qubits, use $O(n\log n)$ gates for a fixed accuracy~\cite{coppersmith1994,cleve2000fast,nam2020approximate}. Algorithm~2 therefore solves the variable-speed problem, to which the QFT cannot be applied, with fewer gates per time step, asymptotically, than any known circuit for a single QFT; we are not aware of a QFT circuit with $O(n)$ gates.
\end{corollary}


\section{Extension to Higher-Dimensional Wave Equations}\label{sec:twod}

In this section, we extend Algorithm~2 to a two-dimensional grid with $N_x\times N_y$ points. We start with the discretization, the first-order system, and the Hamiltonian. Then, we show that each direction admits its own shift conjugation and its own coefficient rotation, which we compress with a continuous triangle approximation. After that, we give the time step and its cost. The key observation is that the two-dimensional Hamiltonian is a sum of two one-dimensional Hamiltonians that share the field $\bm p$, so the circuit of \cref{fig:circuit} is reused once per direction. Finally, we outline the extension to three-dimensional grids. 

\subsection{\texorpdfstring{Discretization and registers}{Discretization and registers}}

We consider $a(x,y)=w(x,y)^2>0$ on the periodic domain $\Omega=[0,1]^2$ and the two-dimensional analog of the conservative equation of \cref{sec:background}, $\partial_{tt}p=\nabla\cdot(a\nabla p)$. We use two spatial registers: $n_x$ qubits $x_0,\dots,x_{n_x-1}$ store the $x$-index $i$, and $n_y$ qubits $y_0,\dots,y_{n_y-1}$ store the $y$-index $j$, with
\begin{equation}
  N_x=2^{n_x},\quad N_y=2^{n_y},\quad N=N_xN_y=2^n,\quad n=n_x+n_y,\quad h_x=1/N_x,\quad h_y=1/N_y .
\end{equation}
A square grid has $n_x=n_y=n/2$. Keeping the two registers separate makes each shift periodic in its own direction: incrementing $i$ never carries into $j$. Let $S_x=\sum_i\ketbra{i}{i+1}$ and $S_y=\sum_j\ketbra{j}{j+1}$ be the shifts of the two registers, as in \cref{eq:D}. The discrete derivative operators are
\begin{equation}\label{eq:D2d}
  D_x=\frac{(S_x-I_x)\otimes I_y}{h_x},\qquad D_y=\frac{I_x\otimes(S_y-I_y)}{h_y}.
\end{equation}
The coefficient matrices are $A_x=W_x^2$ and $A_y=W_y^2$, where $W_x$ and $W_y$ are diagonal $N\times N$ matrices,
\begin{equation}\label{eq:wxy}
  (W_x)_{ij,ij}=\,w^x_{ij}=w\bigl(x_{i+1/2},y_j\bigr),\qquad (W_y)_{ij,ij}=\,w^y_{ij}=w\bigl(x_i,y_{j+1/2}\bigr).
\end{equation}
Both tables sample the same scalar wave speed $w(x,y)$; they differ only in where it is sampled. As in \cref{eq:wj}, each difference $D_d$ lives on the grid edges along direction $d$, so $W_x$ is sampled at the midpoints of the $x$-edges and $W_y$ at the midpoints of the $y$-edges. The resulting discrete wave equation is
\begin{equation}\label{eq:wave2d}
  \frac{\partial^2\bm p}{\partial t^2}=-\bigl(D_x^\dagger A_xD_x+D_y^\dagger A_yD_y\bigr)\bm p .
\end{equation}
The input of the algorithm consists of the two tables of \cref{eq:wxy} and the initial field $p_0(x,y)$.

\subsection{\texorpdfstring{First-order formulation and the Hamiltonian}{First-order formulation and Hamiltonian}}

The first-order system needs one auxiliary field per direction. With $\bm u=(\bm v_x,\bm v_y,\bm p)$,
\begin{equation}\label{eq:first2d}
  \frac{\partial\bm v_x}{\partial t}=W_xD_x\bm p,\qquad
  \frac{\partial\bm v_y}{\partial t}=W_yD_y\bm p,\qquad
  \frac{\partial\bm p}{\partial t}=-D_x^\dagger W_x\bm v_x-D_y^\dagger W_y\bm v_y ,
\end{equation}
which reproduces \cref{eq:wave2d} and conserves $\|\bm v_x\|^2+\|\bm v_y\|^2+\|\bm p\|^2$. The system can be written as $i\,\partial_t\bm u=H\bm u$ with $H=H_x+H_y$, where
\begin{equation}\label{eq:Hxy}
  H_x=\begin{pmatrix}0&0&iW_xD_x\\0&0&0\\-iD_x^\dagger W_x&0&0\end{pmatrix},\qquad
  H_y=\begin{pmatrix}0&0&0\\0&0&iW_yD_y\\0&-iD_y^\dagger W_y&0\end{pmatrix}.
\end{equation}
The state $(\bm v_x,\bm v_y,\bm p)$ has $3N$ entries, so we use two component qubits $c_x,c_y$ and the encoding
\begin{equation}\label{eq:enc2d}
  \ket{v_x}=\ket{0,1},\qquad \ket{v_y}=\ket{1,0},\qquad \ket{p}=\ket{1,1},\qquad \ket{0,0}\ \text{unused},
\end{equation}
where the first label is $c_x$ and the second is $c_y$. With this choice the pair $(v_d,p)$ differs only in qubit $c_d$, with $v\leftrightarrow0$ and $p\leftrightarrow1$, exactly as the component qubit $b$ in one dimension. The unused state is never populated. The Hamiltonian is
\begin{equation}\label{eq:H2d}
  H=\sum_{d\in\{x,y\}}\Bigl(\ketbra{v_d}{p}\otimes iW_dD_d-\ketbra{p}{v_d}\otimes iD_d^\dagger W_d\Bigr)=\sum_{d\in\{x,y\}}\bigl(H_{d,\mathrm{loc}}+H_{d,\mathrm{sh}}\bigr),
\end{equation}
with the local and shift parts
\begin{align}
  H_{d,\mathrm{loc}}&=\frac1{h_d}\,Y^{(d)}\otimes W_d,\qquad Y^{(x)}=Y_{c_x}\otimes\ketbra11_{c_y},\qquad Y^{(y)}=\ketbra11_{c_x}\otimes Y_{c_y},\\
  H_{d,\mathrm{sh}}&=\frac1{h_d}\Bigl(\ketbra{v_d}{p}\otimes iW_dS_d-\ketbra{p}{v_d}\otimes iS_d^\dagger W_d\Bigr),
\end{align}
where $S_x$ and $S_y$ act on their own registers. Thus $H_x=H_{x,\mathrm{loc}}+H_{x,\mathrm{sh}}$ is the one-dimensional Hamiltonian of \cref{eq:H} acting on the pair $(v_x,p)$ along $x$, and $H_y$ is the same on $(v_y,p)$ along $y$. The two do not commute because both act on $\bm p$.

\subsection{Shift conjugation in each direction}

For each direction, define the controlled increment of its own register, controlled by a single component qubit,
\begin{equation}
  V_x=\ketbra00_{c_x}\otimes I+\ketbra11_{c_x}\otimes\bigl(S_x^\dagger\otimes I_y\bigr),\qquad
  V_y=\ketbra00_{c_y}\otimes I+\ketbra11_{c_y}\otimes\bigl(I_x\otimes S_y^\dagger\bigr).
\end{equation}

\begin{theorem}[Two-dimensional shift conjugation]\label{thm:conj2d}
For $d\in\{x,y\}$, $H_{d,\mathrm{sh}}=-V_dH_{d,\mathrm{loc}}V_d^\dagger$, and therefore
\begin{equation}\label{eq:shift2d}
  e^{-iH_{d,\mathrm{sh}}\tau}=V_d\,\mathcal R_{W_d}(-2\tau/h_d)\,V_d^\dagger,\qquad
  \mathcal R_{W_d}(\lambda)=\exp\!\Bigl(-\tfrac{i\lambda}{2}\,Y^{(d)}\otimes W_d\Bigr).
\end{equation}
\end{theorem}
\begin{proof}
Take $d=x$. The operator $Y^{(x)}$ vanishes outside $\mathrm{span}\{\ket{v_x},\ket{p}\}$, where $c_y=1$. On this span, $c_x=0$ for $v_x$ and $c_x=1$ for $p$, so $V_x=\mathrm{diag}(I,S_x^\dagger)$, and the block computation of \cref{thm:conj} gives $V_x(Y^{(x)}\otimes W_x)V_x^\dagger=-h_xH_{x,\mathrm{sh}}$. Outside the span both sides vanish. The case $d=y$ is symmetric.
\end{proof}

Note that $V_x$ also shifts the component $v_y$, for which $c_x=1$. This is harmless: the middle rotation in \cref{eq:shift2d} does not act on $v_y$, so the decrement and the increment cancel there. Hence a single control suffices, and $V_x$ and $V_y$ are the one-dimensional controlled shift of \cref{sec:alg2} with $b$ replaced by $c_x$ or $c_y$. They use $7n_x-6$ and $7n_y-6$ CNOT gates and $n_x-1$ and $n_y-1$ ancilla qubits.

\subsection{\texorpdfstring{Coefficient rotations with the piecewise linear approximation}{Coefficient rotation with the triangle approximation}}

In each direction, the exact coefficient rotation is
\begin{equation}
  \mathcal R_{W_x}(\lambda)=\sum_{i,j}\Lambda_{c_y=1}R_y^{(c_x)}\bigl(\lambda w^x_{ij}\bigr)\otimes\ketbra{i,j}{i,j},\qquad
  \mathcal R_{W_y}(\lambda)=\sum_{i,j}\Lambda_{c_x=1}R_y^{(c_y)}\bigl(\lambda w^y_{ij}\bigr)\otimes\ketbra{i,j}{i,j},
\end{equation}
that is, a rotation of $c_x$ (respectively\ $c_y$) controlled on the other component qubit being $1$, so that it acts only on the pair $(v_x,p)$ (respectively\ $(v_y,p)$). As in one dimension, an exact rotation needs $O(N)$ gates, so we replace each table by a piecewise-affine function.

\paragraph{Tiles and local coordinates.} We divide the domain into $K_x=2^{m_x}$ by $K_y=2^{m_y}$ rectangular tiles, $K=K_xK_y=2^m$ with $m=m_x+m_y$. The $m_x$ and $m_y$ most significant bits of the two registers identify the tile $s=(s_x,s_y)$, and the remaining bits represent the local coordinates
\begin{equation}\label{eq:local2d}
  \ell_x=\frac{1}{N_x}\sum_{k=0}^{n_x-m_x-1}2^kx_k,\qquad \ell_y=\frac{1}{N_y}\sum_{l=0}^{n_y-m_y-1}2^ly_l .
\end{equation}
In the rest of this section, the tiles are squares of side $h_K=1/K_x=1/K_y$, which is the setting of the following lemma; its proof is given in \cref{app:proofs}.

\begin{lemma}[Triangulated interpolation]\label{lem:speed2d}
Let $w\in C^2(\Omega)$. Divide $\Omega$ into squares of side length $h_K$, and split each square along a diagonal into two triangles. Let $\widetilde w$ be the continuous, piecewise affine interpolant matching $w$ at every vertex. Then
\begin{equation}\label{eq:eps2d}
  \|w-\widetilde w\|_\infty\le\frac{h_K^2}{4}\,\|\nabla^2w\|_\infty,
\end{equation}
where $\nabla^2w=\begin{pmatrix}w_{xx}&w_{xy}\\ w_{xy}&w_{yy}\end{pmatrix}$ is the Hessian matrix and $\|\cdot\|$ is the matrix operator norm induced by the Euclidean norm.
\end{lemma}

\begin{figure}[!t]
\centering
\begin{minipage}[b]{0.52\linewidth}\centering
\begin{tikzpicture}
\begin{axis}[view={-35}{25}, width=7.2cm, height=6cm, xmin=0, xmax=1, ymin=0, ymax=1, zmin=0.6, zmax=1.5,
  xlabel={$x$}, ylabel={$y$}, zlabel={$w$}, xtick=\empty, ytick=\empty, ztick=\empty, label style={font=\small}]
  \addplot3[surf, shader=interp, colormap/blackwhite, opacity=0.5, domain=0:1, y domain=0:1, samples=21]
    {1+0.25*sin(deg(1.6*x+0.4))*cos(deg(1.3*y-0.2))+0.08*x*y};
  \addplot3[draw=blue, very thick, fill=blue, fill opacity=0.25]
    coordinates {(0,0,{1+0.25*sin(deg(0.4))*cos(deg(-0.2))})
                 (1,0,{1+0.25*sin(deg(2.0))*cos(deg(-0.2))})
                 (0,1,{1+0.25*sin(deg(0.4))*cos(deg(1.1))})
                 (0,0,{1+0.25*sin(deg(0.4))*cos(deg(-0.2))})};
  \addplot3[draw=red!80!black, very thick, fill=red, fill opacity=0.25]
    coordinates {(1,0,{1+0.25*sin(deg(2.0))*cos(deg(-0.2))})
                 (1,1,{1+0.25*sin(deg(2.0))*cos(deg(1.1))+0.08})
                 (0,1,{1+0.25*sin(deg(0.4))*cos(deg(1.1))})
                 (1,0,{1+0.25*sin(deg(2.0))*cos(deg(-0.2))})};
  \addplot3[only marks, mark=*, mark size=2pt, color=black] coordinates {
    (0,0,{1+0.25*sin(deg(0.4))*cos(deg(-0.2))})
    (1,0,{1+0.25*sin(deg(2.0))*cos(deg(-0.2))})
    (0,1,{1+0.25*sin(deg(0.4))*cos(deg(1.1))})
    (1,1,{1+0.25*sin(deg(2.0))*cos(deg(1.1))+0.08})};
\end{axis}
\end{tikzpicture}\par
\textbf{(a)} Smooth wave speed $w$ (gray) and its two triangles on one tile
\end{minipage}\hfill
\begin{minipage}[b]{0.44\linewidth}\centering
\begin{tikzpicture}[scale=3.2]
  \fill[blue!15] (0,0) -- (1,0) -- (0,1) -- cycle;
  \fill[red!15] (1,0) -- (1,1) -- (0,1) -- cycle;
  \draw[thick] (0,0) rectangle (1,1);
  \draw[thick] (1,0) -- (0,1);
  \foreach \p/\l/\a in {(0,0)/w_{00}/below left, (1,0)/w_{10}/below right, (0,1)/w_{01}/above left, (1,1)/w_{11}/above right}
    {\fill \p circle (0.7pt) node[\a=1pt,font=\small]{$\l$};}
  \node[font=\small,text=blue!70!black] at (0.3,0.3) {lower};
  \node[font=\small,text=blue!70!black] at (0.3,0.18) {$(\alpha_s,\beta_s,\gamma_s)$};
  \node[font=\small,text=red!70!black] at (0.7,0.82) {upper};
  \node[font=\small,text=red!70!black] at (0.7,0.70) {$(\alpha'_s,\beta'_s,\gamma'_s)$};
  \node[font=\scriptsize] at (0.5,-0.15) {$x_s\ \longrightarrow\ x_s{+}h_K$};
\end{tikzpicture}\par
\textbf{(b)} Top view: corner values and the two triangles
\end{minipage}
\caption{Triangle approximation of the wave speed on one tile. (a) The lower (blue) and upper (red) triangles are the planes through three of the four corner values; they share the diagonal, so the approximation is continuous. (b) The lower triangle uses $w_{00}$, $w_{10}$, $w_{01}$ and the parameters \cref{eq:tri-lower}; the upper triangle uses $w_{10}$, $w_{01}$, $w_{11}$ and the parameters \cref{eq:tri-upper}.}\label{fig:tile}
\end{figure}
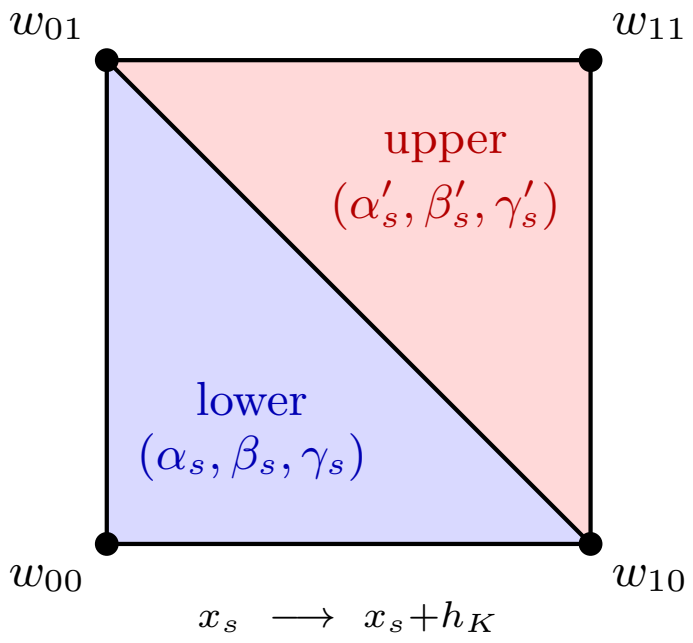

\paragraph{The triangle approximation.} Let $(x_s,y_s)$ be the lower-left corner of tile $s$, and let $w_{00}$, $w_{10}$, $w_{01}$, and $w_{11}$ be the table values at the four corners $(x_s,y_s)$, $(x_s{+}h_K,y_s)$, $(x_s,y_s{+}h_K)$, and $(x_s{+}h_K,y_s{+}h_K)$. We split the tile along the diagonal from $(x_s{+}h_K,y_s)$ to $(x_s,y_s{+}h_K)$ into a lower and an upper triangle (\cref{fig:tile}). On each triangle, the wave speed is approximated by the plane through its three corners,
\begin{equation}\label{eq:plane}
  \widetilde w_{ij}=\alpha+\beta\ell_x+\gamma\ell_y,
\end{equation}
where $(\ell_x,\ell_y)$ are the local coordinates of \cref{eq:local2d}, measured from the anchor $(x_s,y_s)$ of the tile. The parameters are, for the lower triangle, $K_x\ell_x+K_y\ell_y<1$, i.e., below the diagonal,
\begin{equation}\label{eq:tri-lower}
  \alpha_s=w_{00},\qquad \beta_s=K_x(w_{10}-w_{00}),\qquad \gamma_s=K_y(w_{01}-w_{00}),
\end{equation}
and, for the upper triangle, $K_x\ell_x+K_y\ell_y\ge1$, i.e., above the diagonal,
\begin{equation}\label{eq:tri-upper}
  \alpha'_s=w_{10}+w_{01}-w_{11},\qquad \beta'_s=K_x(w_{11}-w_{01}),\qquad \gamma'_s=K_y(w_{11}-w_{10}),
\end{equation}
where $\alpha'_s$ is the value of the upper plane extended to the anchor, so that both triangles use the same coordinates and therefore the same fine bits in the circuit.

All corners are grid samples, so no extra evaluation of $w$ is needed, and the same construction is applied to both tables $W_x$ and $W_y$. Neighboring triangles share their corners and edges, so the approximation is continuous, and it is exactly the interpolant of \cref{lem:speed2d}: the wave-speed error of each table satisfies $\varepsilon_w\le h_K^2\|\nabla^2w\|_\infty/4$.

\paragraph{The circuit.} The triangle that contains a grid point does not depend on the tile. With square tiles on a square grid, $n_x-m_x=n_y-m_y=n'$, and the triangle flag $t=[K_x\ell_x+K_y\ell_y\ge1]$ is the carry out of the $n'$-bit sum of the two local indices. We compute $t$ once per coefficient rotation into an ancilla with a ripple-carry chain of $O(n')$ Toffoli gates, and uncompute it at the end. Since \cref{eq:plane} is a sum over single qubits, \cref{lem:circuit} carries over: for each tile $s$ and each triangle, we apply
\begin{equation}\label{eq:angles2d}
  R_y(\lambda\alpha),\qquad R_y\Bigl(\lambda\frac{\beta\,2^k}{N_x}\Bigr),\ k<n_x-m_x,\qquad R_y\Bigl(\lambda\frac{\gamma\,2^l}{N_y}\Bigr),\ l<n_y-m_y,
\end{equation}
with $(\alpha,\beta,\gamma)$ from \cref{eq:tri-lower} or \cref{eq:tri-upper}. All rotations are conditioned on $f_s\wedge\bar t$ for the lower triangle or on $f_s\wedge t$ for the upper triangle, computed with one Toffoli gate, where the tile flag $f_s$ is the AND of the $m$ coarse bits and the component control; the slope terms are also conditioned on the fine bit $x_k$ or $y_l$. One coefficient rotation therefore uses
\begin{equation}\label{eq:rot2d}
  2K\bigl[1+(n_x-m_x)+(n_y-m_y)\bigr]=2K(n-m+1)
\end{equation}
controlled rotations, plus $O(Km)$ gates for the tile flags and $O(n)$ gates for the triangle flag. 

Here, the factor $2K$ counts the two triangles of each of the $K=K_xK_y$ tiles, and each triangle uses $n-m+1$ rotations, as one segment in one dimension: one offset rotation and one slope rotation per fine bit $x_k$ or $y_l$; in addition, the tile flags cost $O(Km)$ Toffoli gates, and the triangle flag $K_x\ell_x+K_y\ell_y\ge1$, computed once as the carry out of adding the fine indices, costs $O(n)$.

\subsection{Time marching and the total cost}

We use a nested symmetric splitting. Each direction contributes the one-dimensional step of \cref{eq:step2},
\begin{equation}\label{eq:Ud}
  U_d(\tau)=\mathcal R_{\widetilde W_d}\!\bigl(\tfrac{\tau}{h_d}\bigr)\,V_d\,\mathcal R_{\widetilde W_d}\!\bigl(-\tfrac{2\tau}{h_d}\bigr)\,V_d^\dagger\,\mathcal R_{\widetilde W_d}\!\bigl(\tfrac{\tau}{h_d}\bigr),
\end{equation}
which approximates $e^{-iH_d\tau}$ to second order, and the two directions are combined symmetrically,
\begin{equation}\label{eq:U2d}
  U(\Delta t)=U_x\!\bigl(\tfrac{\Delta t}{2}\bigr)\,U_y(\Delta t)\,U_x\!\bigl(\tfrac{\Delta t}{2}\bigr).
\end{equation}
A symmetric composition of second-order symmetric factors is second order~\cite{strang1968}, with local error $O(\Delta t^3)$ and global error $O(\Delta t^2)$. \Cref{fig:circuit2d} shows the circuit.

\begin{figure}[!t]
\centering
\begin{quantikz}[column sep=0.3cm, row sep={0.75cm,between origins}]
\lstick{$c_x$} & \gate[5]{U_x\!\bigl(\tfrac{\Delta t}{2}\bigr)} & \gate[5]{U_y(\Delta t)} & \gate[5]{U_x\!\bigl(\tfrac{\Delta t}{2}\bigr)} & \\
\lstick{$c_y$} & & & & \\
\lstick{$x$-register $\ket{i}$} & \qwbundle{n_x} & & & \\
\lstick{ancilla $\ket{0}$} & \qwbundle{} & & & \rstick{$\ket{0}$}\\
\lstick{$y$-register $\ket{j}$} & \qwbundle{n_y} & & &
\end{quantikz}
\par\smallskip\textbf{(a)} One time step\par\bigskip
\begin{quantikz}[column sep=0.25cm, row sep={0.75cm,between origins}]
\lstick{$c_x$} & \gate[5]{\mathcal R_{\widetilde W_x}\!\bigl(\tfrac{\tau}{h_x}\bigr)} & \ctrl{2} & \gate[5]{\mathcal R_{\widetilde W_x}\!\bigl(-\tfrac{2\tau}{h_x}\bigr)} & \ctrl{2} & \gate[5]{\mathcal R_{\widetilde W_x}\!\bigl(\tfrac{\tau}{h_x}\bigr)} & \\
\lstick{$c_y$} & & & & & & \\
\lstick{$x$-register} & \qwbundle{n_x} & \gate[2]{-1} & & \gate[2]{+1} & & \\
\lstick{ancilla} & \qwbundle{} & & & & & \\
\lstick{$y$-register} & \qwbundle{n_y} & & & & &
\end{quantikz}
\par\smallskip\textbf{(b)} $U_x(\tau)$: shift along $x$, controlled on $c_x$\par\bigskip
\begin{quantikz}[column sep=0.25cm, row sep={0.75cm,between origins}]
\lstick{$c_x$} & \gate[5]{\mathcal R_{\widetilde W_y}\!\bigl(\tfrac{\tau}{h_y}\bigr)} & & \gate[5]{\mathcal R_{\widetilde W_y}\!\bigl(-\tfrac{2\tau}{h_y}\bigr)} & & \gate[5]{\mathcal R_{\widetilde W_y}\!\bigl(\tfrac{\tau}{h_y}\bigr)} & \\
\lstick{$c_y$} & & \ctrl{2} & & \ctrl{2} & & \\
\lstick{$x$-register} & \qwbundle{n_x} & & & & & \\
\lstick{ancilla} & \qwbundle{} & \gate[2]{-1} & & \gate[2]{+1} & & \\
\lstick{$y$-register} & \qwbundle{n_y} & & & & &
\end{quantikz}
\par\smallskip\textbf{(c)} $U_y(\tau)$: shift along $y$, controlled on $c_y$
\caption{Algorithm~2 on an $N_x\times N_y$ grid. (a) One time step is the symmetric composition of \cref{eq:U2d}. (b) The $x$ factor: the coefficient rotation $\mathcal R_{\widetilde W_x}$ rotates $c_x$ conditioned on $c_y=1$ (the pair $(v_x,p)$), and the decrement ($-1$) and increment ($+1$) of the $x$-register are controlled on $c_x$ only. (c) The $y$ factor, with the roles of $x$ and $y$ exchanged. The ancilla register is returned to $\ket0$ by every box.}\label{fig:circuit2d}
\end{figure}

\begin{theorem}[Cost in two dimensions]\label{thm:cost2d}
One time step \cref{eq:U2d} uses nine coefficient rotations, each with $2K(n-m+1)$ controlled rotations, $K$ tile flags with $O(m)$ Toffoli gates each, $2K$ Toffoli gates that select the triangle, and one triangle flag with $O(n)$ gates, plus six controlled shifts with $O(n)$ gates each, where $K=K_xK_y$ and $n=n_x+n_y$. Its gate count is $O(Kn)$, i.e., $O(n)=O(\log N)$ for a fixed number of tiles, the same as in one dimension.
\end{theorem}
\begin{proof}
The step consists of three one-dimensional steps \cref{eq:Ud}. Each of them has two controlled shifts, which cost $O(n_x)$ or $O(n_y)$ gates as in \cref{sec:alg2}, and three coefficient rotations, which cost $2K(n-m+1)$ controlled rotations by \cref{eq:rot2d}, $O(Km)$ gates for the tile flags and $f_s\wedge t$, and $O(n)$ gates for the triangle flag, i.e., $O(Kn)$ gates.
\end{proof}

\subsection{Extension to three dimensions}
The same construction extends to three dimensions. The grid uses three spatial registers with $n_x$, $n_y$, and $n_z$ qubits, and the state $(\bm v_x,\bm v_y,\bm v_z,\bm p)$ has $4N$ entries, so two component qubits encode all four components, and each direction again contributes one controlled shift and one coefficient rotation. The $m_x+m_y+m_z$ most significant bits select a cube $s$, and we split each cube into six tetrahedra  with the same orientation in every cube, so that the approximation is continuous across neighboring cubes. On each tetrahedron, the wave speed is approximated by the affine function through its four vertices, i.e., an offset and one slope per direction, all obtained from the corner values of the cube, so that the approximation is continuous and its error remains $O(h_K^2\|\nabla^2w\|_\infty)$, as in \cref{lem:speed2d}. The tetrahedron that contains a grid point is determined by the ordering of its three local coordinates, which does not depend on the cube and is computed once per coefficient rotation with three comparators, each a carry chain of $O(n)$ gates. Since the affine function is still a sum over single qubits, each tetrahedron needs one rotation for its offset and one rotation per fine bit for its slopes, conditioned on the cube flag and the tetrahedron flag. One coefficient rotation therefore uses $6K(n-m+1)$ controlled rotations plus $O(Km)$ gates for the cube flags and $O(n)$ gates for the tetrahedron flags, with $K=K_xK_yK_z$, $n=n_x+n_y+n_z$, and $m=m_x+m_y+m_z$, so the cost of one time step remains $O(n)=O(\log N)$ for a fixed number of cubes.
\section{Error Analysis}\label{sec:error}

In this section, we analyze the error introduced by the line segments. We start with the error of the wave speed. Then, we bound its effect on the Hamiltonian. Finally, we show that the effect on the solution of the wave equation grows at most linearly in time and does not depend on $N$. All circuits of \cref{sec:segments,sec:alg2} are exact for the approximated wave speed, so the line segments are the only approximation besides the time splitting. Throughout, $\widetilde H=H(\widetilde W)$ denotes \cref{eq:H} with $W$ replaced by $\widetilde W$; by \cref{thm:conj}, Algorithm~2 implements exactly the Strang splitting of $\widetilde H$.

\subsection{The approximation error of the wave-speed}

\begin{lemma}[Line-segment error]\label{lem:eps}
Let $w\in C^2[0,1]$ and let $h_K$ be the linear interpolation grid size. Then the piecewise-linear interpolant $\widetilde w$ of \cref{eq:lsq}, which joins the first and last points of each interval, satisfies
\begin{equation}\label{eq:eps}
  \|w-\widetilde w\|_\infty\le\frac{h_K^2}{8}\,\|w''\|_\infty .
\end{equation}
In particular, with $h_K=1/K$ and $w_j=w(j/N)$, $\varepsilon_w:=\max_j|\widetilde w_j-w_j|\le\|w''\|_\infty/(8K^2)$.
\end{lemma}
This is a well known result from polynomial interpolation. The proof is given in \cref{app:proofs}. Doubling $K$ thus reduces the wave-speed error by at most a factor of four.

\subsection{The resulting Hamiltonian error}

\begin{theorem}[Hamiltonian error]\label{thm:H}
The approximated Hamiltonian satisfies
\begin{equation}\label{eq:dH}
  \|\Delta t(\widetilde H-H)\|=\Delta t\|(\widetilde W-W)D\|\le 2 \Delta t N\varepsilon_w\le\Delta t \frac{N\,\|w''\|_\infty}{4K^2},
\end{equation}
and the exact evolutions differ by at most $\|e^{-i\widetilde H\Delta t}-e^{-iH\Delta t}\|\le 2N\Delta t\,\varepsilon_w$.
\end{theorem}
\begin{proof}
$\widetilde H-H$ is Hermitian with off-diagonal blocks $X=i(\widetilde W-W)D$ and $X^\dagger$, so its norm equals $\|X\|\le\|\widetilde W-W\|\,\|D\|=\varepsilon_w\|S-I\|/h\le2N\varepsilon_w$. The evolution bound follows from Duhamel's formula, $e^{-i\widetilde Ht}-e^{-iHt}=-i\int_0^te^{-i\widetilde H(t-\tau)}(\widetilde H-H)e^{-iH\tau}\,d\tau$.
\end{proof}

\Cref{thm:H} is a worst-case bound: the factor $\|D\|=2N$ is attained only by the highest-frequency grid mode. It therefore answers the question of the effect on the Hamiltonian, but it overestimates the effect on smooth wave fields.

\subsection{\texorpdfstring{The stability of the solution with respect to the wave speed}{Stability of the solution with respect to the wave speed}}

The next theorem bounds the effect of the approximated wave speed on the solution of the wave equation \cref{eq:gen_conservative_wave} itself. It compares the exact solution with the solution for the approximated speed, both starting from the same initial data.

\begin{theorem}[Speed stability]\label{thm:sol}
Let $\Omega=[0,L]$. Suppose that $w,\widetilde w\in W^{1,\infty}(\Omega)$ are time-independent and satisfy
\begin{equation}
  0<c\le w(x),\,\widetilde w(x)\le C .
\end{equation}
Let $u$ and $\widetilde u$ solve
\begin{equation}
  u_{tt}=w(x)^2u_{xx},\qquad \widetilde u_{tt}=\widetilde w(x)^2\widetilde u_{xx},
\end{equation}
with periodic boundary conditions on $\Omega$ and identical real-valued initial data
\begin{equation}
  u(x,0)=\widetilde u(x,0)=f(x),\qquad u_t(x,0)=\widetilde u_t(x,0)=g(x),
\end{equation}
where $f\in H^2(\Omega)$ and $g\in H^1(\Omega)$. Define
\begin{equation}
  \varepsilon=\|w-\widetilde w\|_\infty,\qquad \delta=\|w^2-\widetilde w^2\|_\infty,\qquad
  R=\bigl(\|wf_{xx}\|_2^2+\|g_x\|_2^2\bigr)^{1/2}.
\end{equation}
Then, for every $T\ge0$,
\begin{equation}\label{eq:speed-stability}
  \sup_{0\le t\le T}\|u(t)-\widetilde u(t)\|_\infty\le\frac{\sqrt L\,\delta T}{c^2}\bigl(2R+\|g_x\|_2\bigr)\le\frac{6\sqrt L\,CR}{c^2}\,T\varepsilon .
\end{equation}
All spatial norms are taken over $\Omega$.
\end{theorem}
We defer the proof to \cref{app:proofs}. It combines two energy arguments: a weighted energy of $u_t$ bounds the second derivative of the solution, and an energy of the error $e=\widetilde u-u$ bounds $\|e_x\|_2$, which controls $e$ up to its weighted mean; the mean is controlled separately by a conservation law. The bound depends on the wave speed only through $\varepsilon$, on the initial data only through $R$, and on time linearly. In particular, it does not depend on the grid: it is a property of the wave equation with the approximated speed, whose discretization Algorithm~2 simulates without further approximation besides the time splitting (\cref{thm:conj}). Combining \cref{eq:speed-stability} with \cref{lem:eps} gives
\begin{equation}\label{eq:Kreq}
  \sup_{0\le t\le T}\|u(t)-\widetilde u(t)\|_\infty\le\frac{3\sqrt L\,CR\,\|w''\|_\infty}{4c^2}\,\frac{T}{K^2},
\end{equation}
so if we decompose $[0,1]$ into $K$ segments with equispaced grids, a target accuracy $\varepsilon$ is reached with $K=O(1/\sqrt{\varepsilon})$ segments, independently of $N$: the number of segments depends on the smoothness of the wave speed and on the simulated time, not on the resolution of the grid.

\subsection{The error in the simulated state}

We first compare exact-in-time evolutions on the same grid. Write
$\psi(t)=(\bm v(t),\bm p(t))^{\mathsf T}$ for the solution with edge
speeds $W$, and $\widetilde\psi(t)$ for the solution with the interpolated
speeds $\widetilde W$. All vector norms below are Euclidean.

\begin{lemma}[Stability of the discrete state for data at rest]
\label{lem:discrete-speed-stability}
Suppose the diagonal entries of $W$ and $\widetilde W$ are at least
$c>0$. Let $\varepsilon_w=\|\widetilde W-W\|$ and take the same
initial data $\psi_0=(0,\bm p_0)^{\mathsf T}$ in both evolutions.
Then
\begin{equation}\label{eq:discrete-speed-stability}
  \|\widetilde\psi(\Delta t)-\psi(\Delta t)\|
  \le \frac{3\Delta t\varepsilon_w}{c}\,\|WD\bm p_0\|,
  \qquad t\ge 0 .
\end{equation}
\end{lemma}

\begin{proof}
Let $A(W)=-iH(W)$ be the skew-Hermitian generator in
\cref{eq:semidiscrete}, and set
$J=\operatorname{diag}(\widetilde W^{-1}W,I)$. Direct multiplication gives
\[
 A(\widetilde W)J-JA(W)=
 \begin{pmatrix}
  0 & \widetilde W^{-1}(\widetilde W^2-W^2)D\\
  0 & 0
 \end{pmatrix}.
\]
For any corresponding entries $w,\widetilde w\ge c$,
$|(\widetilde w^2-w^2)/(\widetilde w w)|
=|\widetilde w-w|(1/w+1/\widetilde w)\le 2\varepsilon_w/c$.
Thus the norm of the right-hand side applied to $\psi(t)$ is at most
$(2\varepsilon_w/c)\|WD\bm p(t)\|$. Unitarity and time independence give
\[
 \|WD\bm p(t)\|\le\|\dot\psi(t)\|
 =\|A(W)\psi_0\|=\|WD\bm p_0\|.
\]
The difference $z=\widetilde\psi-J\psi$ has $z(0)=0$ and satisfies
$\dot z=A(\widetilde W)z+[A(\widetilde W)J-JA(W)]\psi$.
Integration against the unitary propagator for $A(\widetilde W)$ gives
$\|z(t)\|\le(2t\varepsilon_w/c)\|WD\bm p_0\|$.
Finally, $\bm v(0)=0$ and $\dot{\bm v}=WD\bm p$ imply
$\|\bm v(t)\|\le t\|WD\bm p_0\|$. Hence
$\|(J-I)\psi(t)\|\le(t\varepsilon_w/c)\|WD\bm p_0\|$.
Adding the two bounds proves \cref{eq:discrete-speed-stability}.
\end{proof}

For nonzero $\bm p_0$, the relative bound is uniform under grid
refinement whenever $\|WD\bm p_0\|/\|\bm p_0\|$ stays bounded and
$c$ is independent of the grid. For the sampled cosine on the periodic
unit interval used in our experiments,
\[
 \frac{\|WD\bm p_0\|}{\|\bm p_0\|}
 \le 2N\sin(\pi/N)\|W\|\le 2\pi\|W\|.
\]
The endpoint interpolation bound in \cref{lem:eps} then gives an
$O(T/K^2)$ relative state error due to the speed approximation.
The same proof applies in two dimensions with $D$ the stacked
directional differences and $W=\operatorname{diag}(W_x,W_y)$.
For square tiles of side $1/K_x$ and smooth initial data with a
uniformly bounded relative weighted gradient, the coefficient contribution
is $O(T/K_x^2)$, or $O(T/K)$ in terms of the total tile count $K=K_x^2$.

\begin{corollary}[Error of Algorithm 2 on a fixed one-dimensional grid]
\label{cor:total}
Let $\widetilde U(\Delta t)$ be the Strang step of \cref{eq:step2},
$T=M\Delta t$ and $\widetilde\Lambda=\|\widetilde W\|/h$.
For any nonzero initial state, the relative error satisfies
\begin{equation}\label{eq:fixed-grid-total}
 \frac{\|\widetilde U(\Delta t)^M\psi_0-e^{-iHT}\psi_0\|}
      {\|\psi_0\|}
 \le \frac{(\widetilde\Lambda T)^3}{2M^2}
       +2NT\varepsilon_w .
\end{equation}
Under the assumptions of \cref{lem:discrete-speed-stability}, one may
replace the second term by
$3T\varepsilon_w\|WD\bm p_0\|/(c\|\bm p_0\|)$.
\end{corollary}

\begin{proof}
Insert $e^{-i\widetilde H T}\psi_0$ between the two states and use
the triangle inequality. The first term follows from \cref{lem:strang}
applied to $\widetilde H$. The second follows from \cref{thm:H},
or from \cref{lem:discrete-speed-stability} for data at rest.
\end{proof}

The reference in \cref{eq:fixed-grid-total} is the exact-speed
semidiscrete evolution. A comparison with the continuum field also
requires a spatial discretization estimate. For a smooth continuum
solution sampled on its staggered grid, let $P_h$ denote sampling
and $r_h=\partial_tP_h\psi-A(W)P_h\psi$ the spatial residual.
With identical sampled initial data, unitarity bounds the spatial
error at $T$ by $\int_0^T\|r_h(t)\|_h\,dt$, where
$\|\cdot\|_h=\sqrt h\,\|\cdot\|_2$ in one dimension. The two midpoint
differences have $O(h^2)$ residual when the third spatial derivatives
of $p$ and $wv$ are uniformly bounded. This gives a separate $O(Th^2)$
spatial contribution on a fixed time interval under these assumptions.

\medskip 

\begin{remark}
Algorithm~1 uses one set of lines for the local term and a second set, through the shifted samples $w_{j-1}$, for the carry terms, so its effective Hamiltonian uses one approximation $\widetilde W$ in $\Hloc$ and another in $\Hsh$. \Cref{thm:H} still applies with $\varepsilon_w$ replaced by the larger of the two errors, but \cref{thm:sol} requires the single consistent approximation used by Algorithm~2, which simulates a genuine discrete wave equation with wave speed $\widetilde w$.
\end{remark}

\section{Experimental Results}\label{sec:results}

In this section, we evaluate the two algorithms. We start by describing the experimental setup and confirming the correctness of the circuits. Then, we show the effect of the number of segments $K$ on the approximation and on the simulated dynamics, and the effect of the number of time steps $M$. Finally, we compare the circuit cost of the two algorithms as the number of qubits and the number of segments grow and evaluate the two-dimensional extension with the triangle approximation.

\subsection{Experimental setup}

We implement both algorithms in Qiskit statevector simulator~\cite{qiskit2024}. The coefficient is $a(x)=1+0.6\sin(2\pi x)$, sampled at the cell edges, $a_j=a((j+\frac12)h)$, so the wave speed $w_j=\sqrt{a_j}$ varies between $0.63$ and $1.26$. The field starts from $p_j(0)=\cos(2\pi j/N)$ at rest, $\bm v(0)=0$.
We evolve to $T=1$ and report the kinetic energy $\mathrm{KE}(t)=\frac1{2N}\sum_jv_j(t)^2$.
The classical reference is the exact solution of the semi-discrete system obtained by diagonalizing $H$. To isolate the line-segment error, we also report the relative state error $\|\widetilde\psi(T)-\psi_{\mathrm{ex}}(T)\|/\|\psi(0)\|$, where $\psi_{\mathrm{ex}}$ uses the exact wave speed ($K=N$) and the same $M$. All simulations of Algorithm~2 use the nearest-neighbor circuit of \cref{thm:nn}; the logical circuit of \cref{alg:alg2} is used for the logical gate counts. Circuit costs are counted after decomposing each circuit into CNOT and single-qubit gates.

\subsection{Effect of the number of segments on the approximation}

\begin{figure}[!t]
\centering
\includegraphics[width=\linewidth]{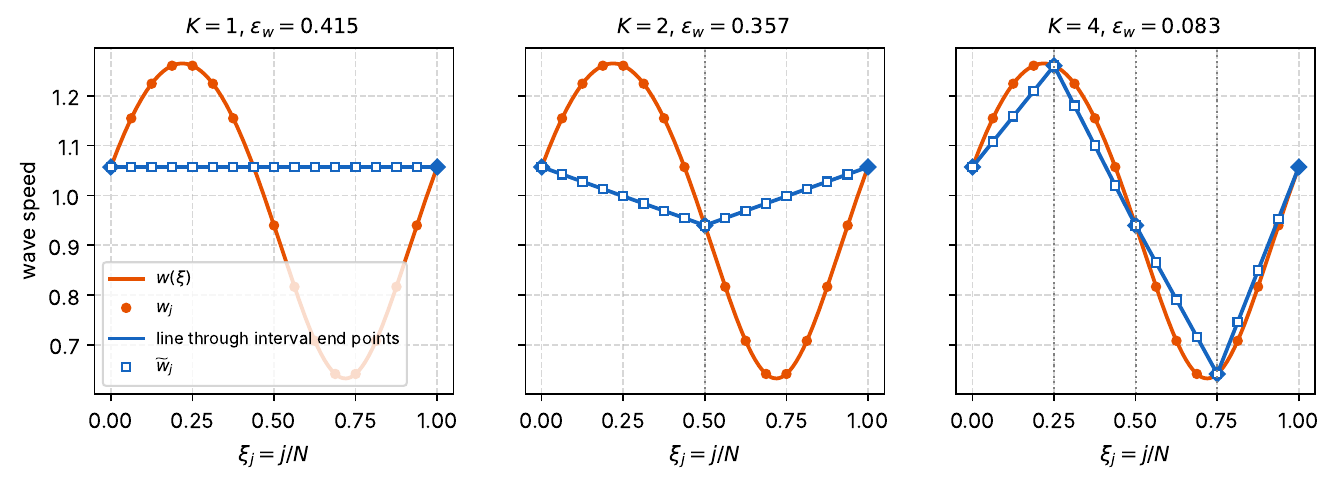}
\caption{Wave speed $w$ (orange) and its line-segment approximation (blue) for $N=16$ and $K=1,2,4$. Each blue line joins the first and last points of its interval (diamonds); squares mark the approximated values $\widetilde w_j$ at the grid points. Dotted lines mark segment boundaries.}\label{fig:wfit}
\end{figure}

\Cref{fig:wfit} shows the wave speed and its line-segment approximation for $N=16$. The figure shows that, for $K=1$, the line joins two equal end points of the periodic wave speed and is therefore constant ($\varepsilon_w=0.415$). For $K=2$, the two lines meet at the minimum-slope points and miss both extrema ($\varepsilon_w=0.357$). Four lines already follow the wave speed closely ($\varepsilon_w=0.083$). This highlights that a few segments suffice for a smooth wave speed.

\begin{figure}[!t]
\centering
\includegraphics[width=\linewidth]{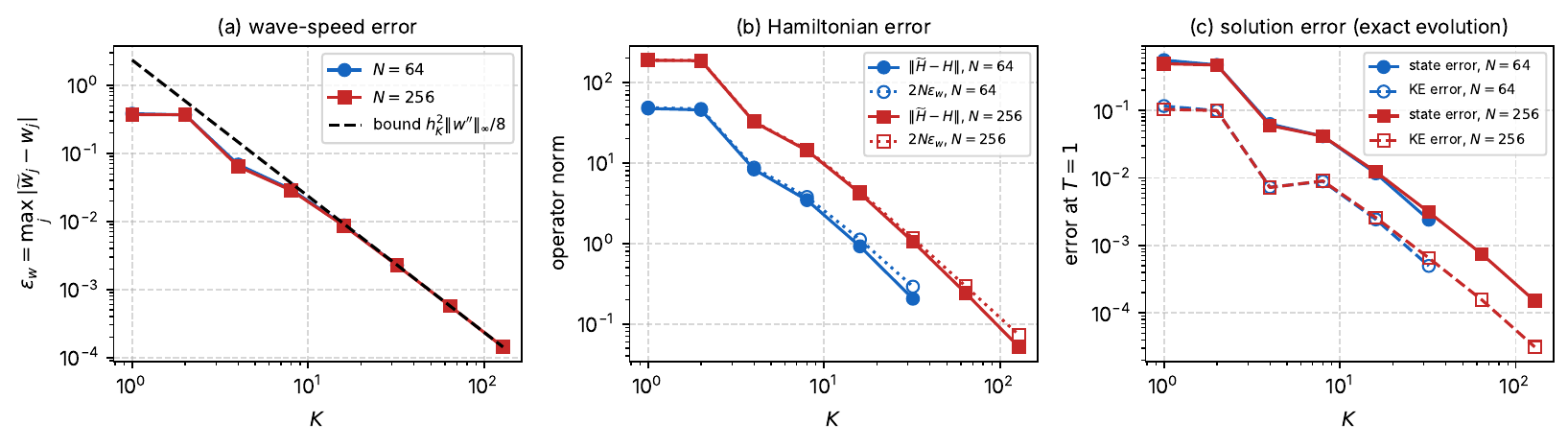}
\caption{Effect of $K$ for $N=64$ and $N=256$: (a) wave-speed error and the bound of \cref{lem:eps}, (b) Hamiltonian error and the bound of \cref{thm:H}, (c) relative state error and KE error at $T=1$ under exact evolution.}\label{fig:errK}
\end{figure}

\begin{table}[!t]
\centering
\caption{Effect of $K$ on the wave-speed, Hamiltonian, and solution errors (exact evolution to $T=1$).}\label{tab:theory}
\begin{tabular}{@{}rccccccc@{}}
\toprule
& \multicolumn{2}{c}{$\varepsilon_w$} & bound & \multicolumn{2}{c}{$\|\widetilde H-H\|$} & \multicolumn{2}{c}{relative state error}\\
\cmidrule(lr){2-3}\cmidrule(lr){5-6}\cmidrule(lr){7-8}
$K$ & $N=64$ & $N=256$ & \cref{eq:eps} & $N=64$ & $N=256$ & $N=64$ & $N=256$\\
\midrule
1  & 0.382  & 0.371  & 2.34   & 47.6 & 189  & 0.559  & 0.494\\
2  & 0.367  & 0.368  & 0.585  & 45.7 & 187  & 0.474  & 0.472\\
4  & 0.068  & 0.064  & 0.146  & 8.31 & 32.3 & 0.063  & 0.060\\
8  & 0.030  & 0.029  & 0.037  & 3.45 & 14.3 & 0.041  & 0.042\\
16 & 0.0087 & 0.0086 & 0.0091 & 0.92 & 4.20 & 0.0117 & 0.0124\\
32 & 0.0023 & 0.0023 & 0.0023 & 0.21 & 1.05 & 0.0024 & 0.0031\\
\bottomrule
\end{tabular}
\end{table}

\Cref{fig:errK} and \cref{tab:theory} show the effect of $K$ on the three error measures. Panel~(a) confirms that the wave-speed error stays below the bound $\|w''\|_\infty/(8K^2)$ of \cref{lem:eps} and decays as $O(1/K^2)$; for $K\ge16$ the measured error is within $5\%$ of the bound, which shows that the bound is tight. Panel~(b) shows that the Hamiltonian error follows the bound $2N\varepsilon_w$ of \cref{thm:H} closely and therefore grows with $N$: it is $4.6\times$ larger for $N=256$ than for $N=64$ at $K=16$. In contrast, panel~(c) shows that the solution error is nearly the same for both grids, as expected from the grid-independent bound of \cref{thm:sol} and \cref{lem:discrete-speed-stability}: it drops from $0.063$ and $0.060$ for $K=4$ to $0.012$ for $K=16$ and to $0.0024$ and $0.0031$ for $K=32$, and reaches $7.5\times10^{-4}$ for $K=64$ on the larger grid. This is due to the smoothness of the wave field, which never excites the high-frequency modes that attain the worst-case bound.

\subsection{Effect of the number of segments on the simulated dynamics}

\begin{figure}[!t]
\centering
\includegraphics[width=\linewidth]{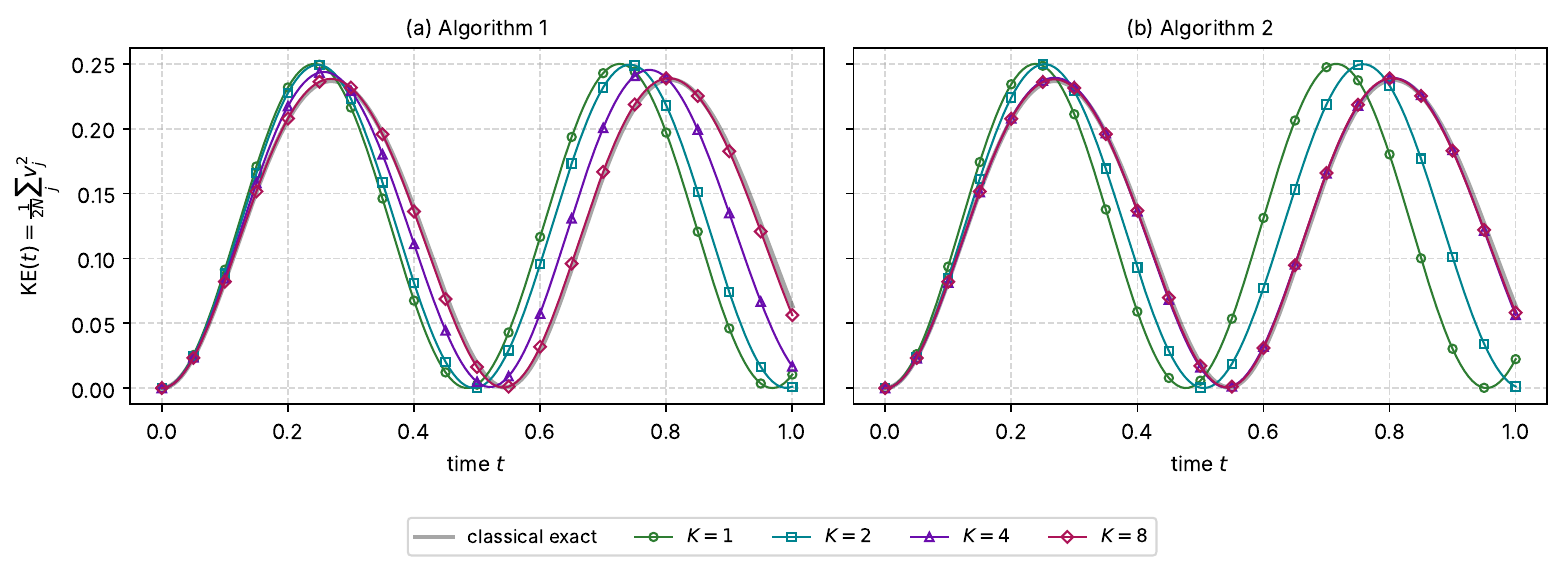}
\caption{Kinetic energy from the statevector simulator for $N=16$, $M=160$, and $K=1,2,4,8$, compared to the exact classical solution: (a) Algorithm~1, (b) Algorithm~2.}\label{fig:keK}
\end{figure}

\begin{table}[!t]
\centering
\caption{Statevector simulation for $N=16$, $M=160$, $T=1$. The relative state error is measured against the exact-speed circuit; the KE error is measured against the exact classical solution and includes the Strang error of $0.0018$.}\label{tab:sim}
\begin{tabular}{@{}rccccc@{}}
\toprule
& & \multicolumn{2}{c}{relative state error} & \multicolumn{2}{c}{max KE error}\\
\cmidrule(lr){3-4}\cmidrule(lr){5-6}
$K$ & $\varepsilon_w$ & Alg.~1 & Alg.~2 & Alg.~1 & Alg.~2\\
\midrule
1 & 0.415 & 0.732 & 0.823 & 0.141  & 0.156\\
2 & 0.357 & 0.614 & 0.497 & 0.117  & 0.094\\
4 & 0.083 & 0.301 & 0.107 & 0.060  & 0.0066\\
8 & 0.033 & 0.056 & 0.042 & 0.0069 & 0.0051\\
\bottomrule
\end{tabular}
\end{table}

\Cref{fig:keK} shows the kinetic energy computed by the two circuits on the simulator for $N=16$ grid points. The figure shows that $K=1$, a constant wave speed, oscillates visibly faster than the exact solution, $K=2$ is closer, and Algorithm~2 reproduces the exact energy exchange from $K=4$ onward, while Algorithm~1 needs $K=8$. \Cref{tab:sim} quantifies this. The relative state error of Algorithm~2 decreases from $0.823$ for $K=1$ to $0.107$ for $K=4$ and $0.042$ for $K=8$, and its KE error for $K=4$ is $0.0066$, less than four times the Strang error of $0.0018$. Algorithm~2 is more accurate than Algorithm~1 for every $K\ge2$; at $K=4$, the state error of Algorithm~1 is $2.8\times$ larger and its KE error $9\times$ larger. This is due to the fact that Algorithm~1 uses one set of lines for the local term and another set, through the one-cell-shifted samples $w_{j-1}$, for the shift term. The difference operator $D=(S-I)/h$ amplifies the mismatch between the two approximations by $1/h$, whereas Algorithm~2 uses the same $\widetilde W$ in all three rotations. A classical evolution with the two mismatched approximations reproduces the error of Algorithm~1 ($0.301$) and shows that it does not grow with $N$ ($0.279$ for $N=64$ and $0.277$ for $N=256$).

\subsection{Effect of the number of time steps}

\begin{figure}[!t]
\centering
\includegraphics[width=0.55\linewidth]{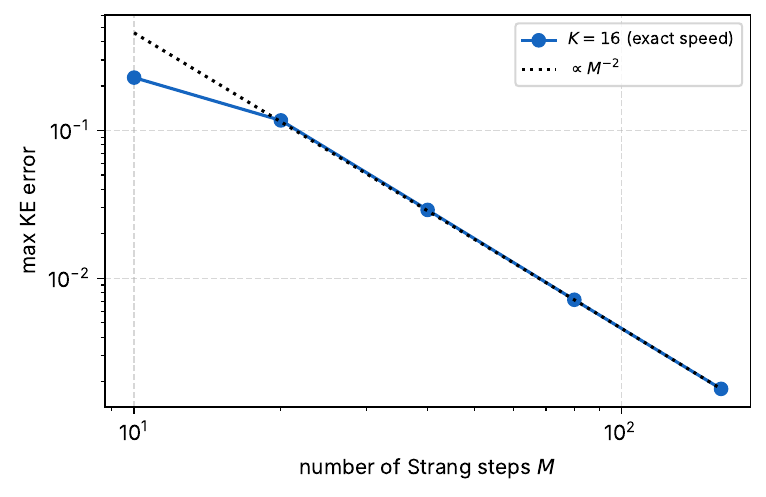}
\caption{Maximum KE error of Algorithm~2 versus the number of time steps $M$ for $N=16$ and the exact wave speed ($K=16$); the dotted line shows the $M^{-2}$ rate.}\label{fig:keM}
\end{figure}

\Cref{fig:keM} shows the maximum KE error of Algorithm~2 as the number of time steps increases for the exact wave speed ($K=16=N$), so that only the splitting error remains. The error decreases by a factor of four per doubling of $M$ from $M=20$ onward, from $0.117$ at $M=20$ to $0.029$, $0.0072$, and $0.0018$ at $M=40$, $80$, and $160$, which confirms the second-order accuracy of the Strang splitting. Together with \cref{tab:sim}, this highlights the two independent knobs of \cref{cor:total}: $M$ controls the splitting error and $K$ controls the approximation error.

\subsection{Circuit cost versus the number of qubits}

\begin{figure}[!t]
\centering
\includegraphics[width=\linewidth]{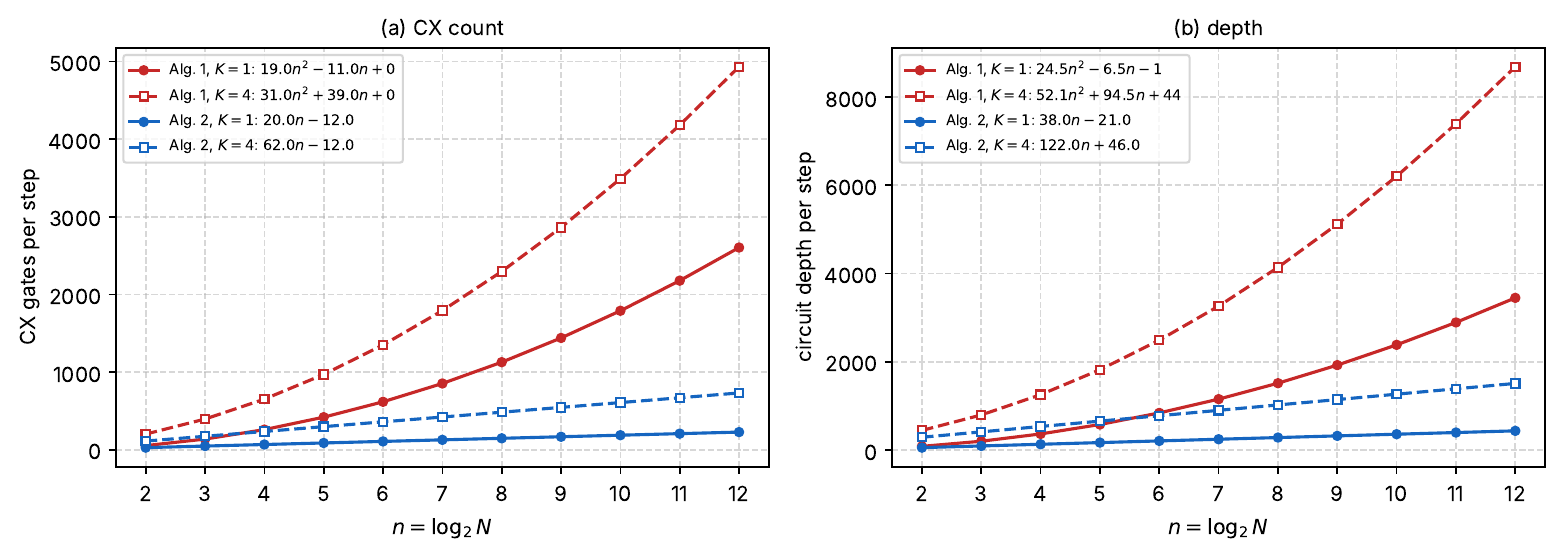}
\caption{CNOT count (a) and depth (b) of one time step of the two algorithms versus $n=\log_2N$, with least-squares fits.}\label{fig:costn}
\end{figure}

\Cref{fig:costn} shows the cost of one time step as the grid grows from $N=4$ to $N=4096$. The figure confirms the complexity of \cref{thm:alg1} and the linear cost of Algorithm~2. The CNOT count of Algorithm~2 is exactly $20n-12$ for $K=1$ and $62n-12$ for $K=4$, matching $2(7n-6)+3G_R(n,K)$ with $G_R$ from \cref{eq:GR}, and its depth is $38n-21$ and $122n+46$. The CNOT count of Algorithm~1 is quadratic, $19n^2-11n$ for $K=1$ and $31n^2+39n$ for $K=4$. At $n=12$, Algorithm~2 uses $228$ CNOT gates versus $2{,}604$ for Algorithm~1, an $11.4\times$ reduction. Panel~(b) shows the same behavior for the depth, which is $24.5n^2-6.5n-1$ for Algorithm~1 with $K=1$ versus $38n-21$ for Algorithm~2, a $7.9\times$ reduction at $n=12$. This is due to the $n$ repetitions of the coefficient rotation in Algorithm~1, which Algorithm~2 replaces with a single rotation between two linear-cost controlled shifts. Algorithm~2 uses $2n$ qubits and Algorithm~1 uses $2n+1$.

\subsection{Circuit cost versus the number of segments}

\begin{figure}[!t]
\centering
\includegraphics[width=\linewidth]{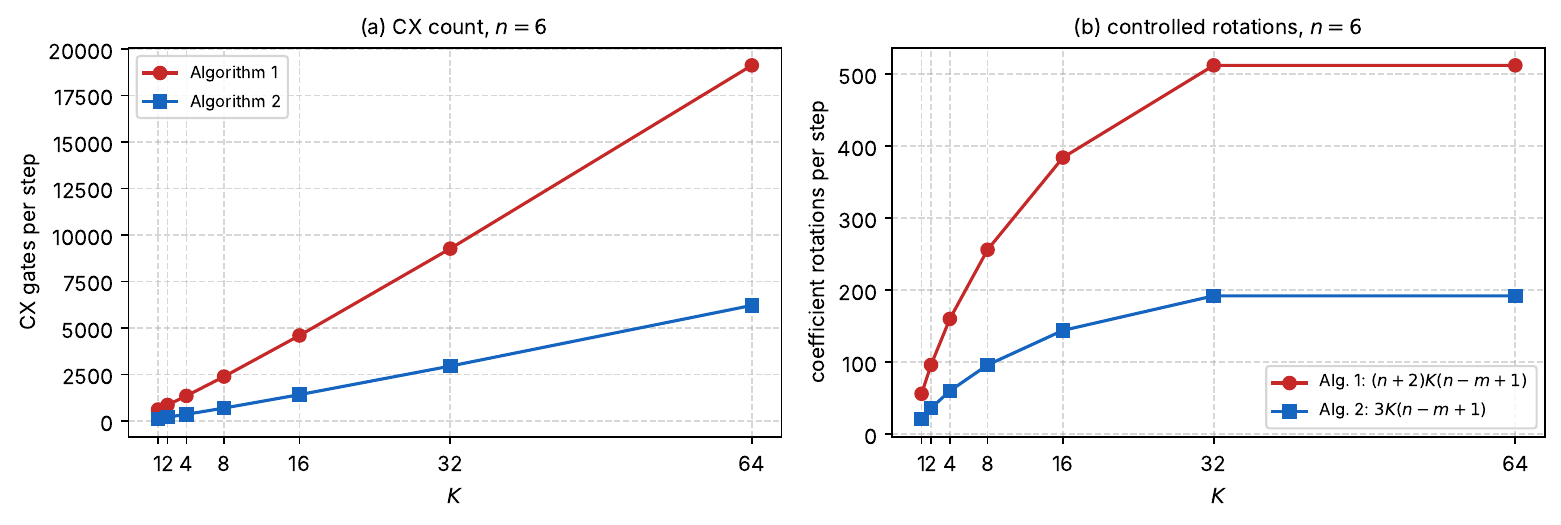}
\caption{Cost of one time step versus $K$ for $n=6$ ($N=64$): (a) CNOT count, (b) number of controlled rotations.}\label{fig:costK}
\end{figure}

\Cref{fig:costK} shows the effect of $K$ on the cost for $N=64$. The figure shows that the number of controlled rotations follows $(n+2)K(n-m+1)$ for Algorithm~1 and $3K(n-m+1)$ for Algorithm~2, and saturates at $K=N/2$ because each doubling of $K$ removes one fine qubit from every segment. The CNOT count grows roughly linearly with $K$ because of the segment flags. Algorithm~2 uses $5.7\times$ fewer CNOT gates than Algorithm~1 for $K=1$, $3.8\times$ fewer for $K=4$, and $3.1\times$ fewer even for $K=N$, since Algorithm~1 repeats the coefficient rotation for every carry class. Together with \cref{tab:theory}, this highlights that a small fixed $K$, such as $K=16$ to $32$, gives a sub-percent solution error at a cost linear in $n$.

\subsection{Gate count on IBM quantum hardware}\label{sec:reshw}

\begin{figure}[!t]
\centering
\includegraphics[width=\linewidth]{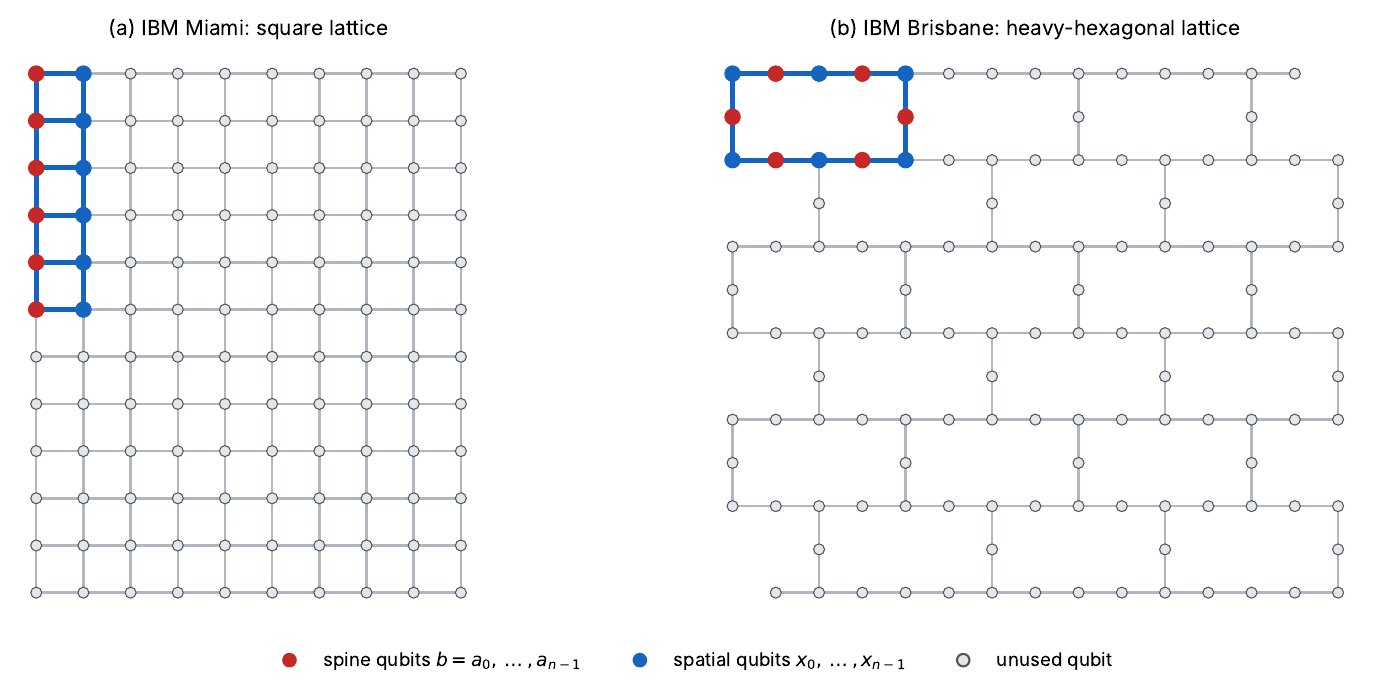}
\caption{Qubit connectivity of (a) IBM Miami, a square lattice, and (b) IBM Brisbane, a heavy-hexagonal lattice; IBM Torino has the same heavy-hexagonal pattern with $133$ qubits. Lines are the couplers, i.e., the pairs on which a two-qubit gate can be applied. Colored qubits show the placement of one Strang step of Algorithm~2 for $n=6$: on the square lattice, the spine and the spatial qubits occupy two neighboring columns, as in \cref{fig:layout}; on the heavy-hexagonal lattice, they alternate along a path.}\label{fig:topo}
\end{figure}

To assess the cost on real hardware, we transpile one Strang step of Algorithm~2 (\cref{thm:nn}) with $K=1$ to three IBM processors: IBM Miami, whose qubits form a square lattice, and IBM Torino and IBM Brisbane, whose qubits form a heavy-hexagonal lattice (\cref{fig:topo}). We use optimization level~3. The reported counts are therefore taken after every gate has been decomposed into the native gates of the machine and after any SWAP gates required by the connectivity have been inserted. A two-qubit gate can only be applied to a pair of physically coupled qubits; any other pair must first be brought together with SWAP gates of three CNOT gates each, which is the routing problem. In Algorithm~2: the controlled shift passes the carry along the spine, and the coefficient rotation moves $b$ and $f_s$ along the spine past the spatial qubits (\cref{sec:layout}).

\begin{figure}[!t]
\centering
\includegraphics[width=0.6\linewidth]{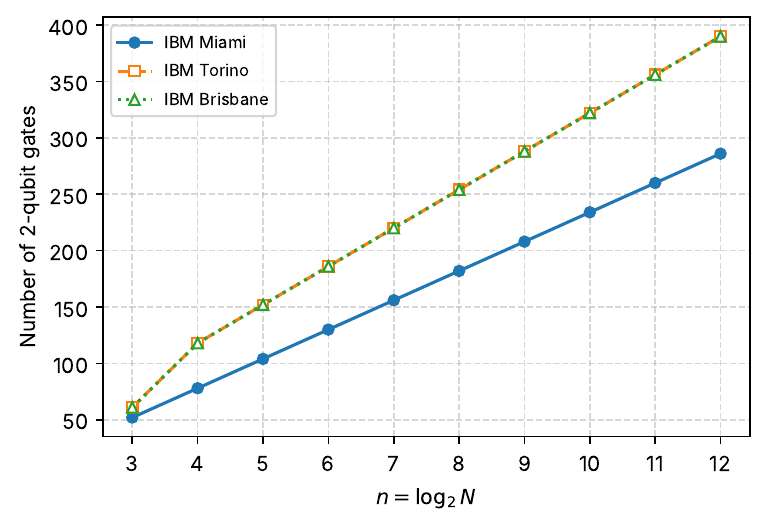}
\caption{Number of two-qubit gates in one Strang step of Algorithm~2 ($K=1$) versus $n$, after transpilation to the coupling map and native gate set of each IBM processor.}\label{fig:hw}
\end{figure}

The topologies differ in how well they host this layout. In the square lattice, every qubit has four neighbors, so the \cref{thm:nn} circuit, in which each spine qubit $a_k$ is coupled to $a_{k-1}$, $a_{k+1}$, and $x_k$, embeds directly, and no SWAP gate is needed. In the heavy-hexagonal lattice, qubits have at most three neighbors and the qubits with three neighbors are isolated from each other, so the circuit cannot be embedded. We therefore place the qubits along a path, $b=a_0,x_0,a_1,x_1,\dots a_n,x_n$ (\cref{thm:nn}), on which neighboring spine qubits are two positions apart, and the transpiler inserts SWAP gates to bring them together.

\Cref{fig:hw} shows that the number of two-qubit gates grows linearly with $n$, i.e., $O(n)$, on all three machines, so the linear scaling of \cref{thm:nn} is preserved after mapping to the native gates of real devices. IBM Miami requires the fewest two-qubit gates, because its square lattice contains the proposed algorithm layout of \cref{thm:nn} directly; on the heavy-hexagonal lattices of IBM Torino and IBM Brisbane, the qubits are placed along a path, which requires additional gates but keeps the growth linear.

\subsection{\texorpdfstring{Two-dimensional wave equation}{Two-dimensional wave equation}}\label{sec:res2d}

\begin{figure}[!t]
\centering
\includegraphics[width=\linewidth]{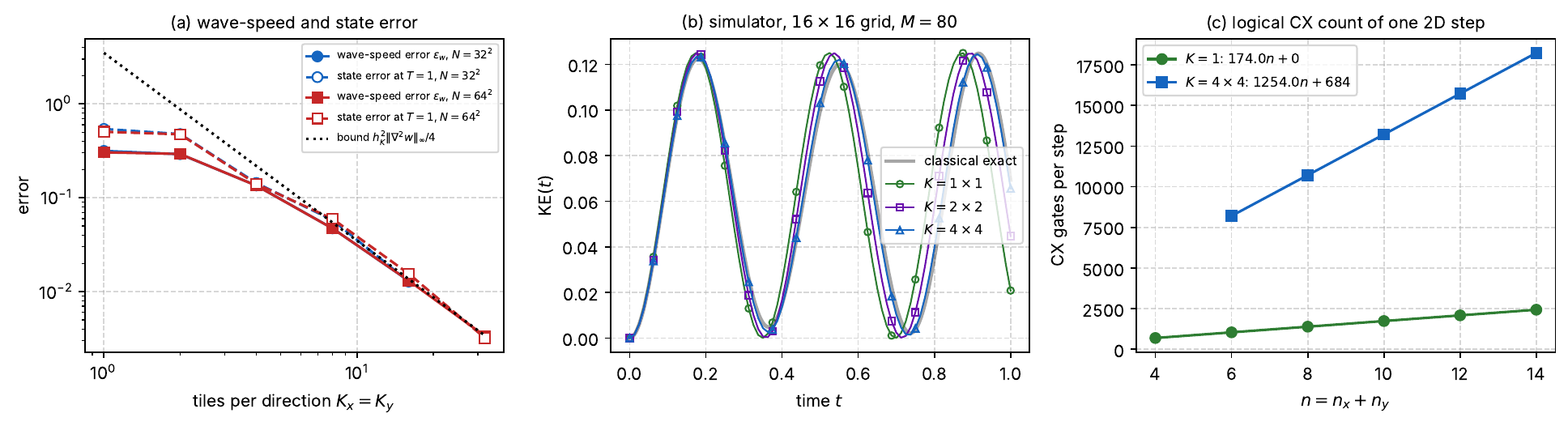}
\caption{Two-dimensional extension with $a(x,y)=1+0.5\sin(2\pi x)\cos(2\pi y)$ and the triangle approximation. (a) Wave-speed error $\varepsilon_w$ (solid), the bound $h_K^2\|\nabla^2w\|_\infty/4$ of \cref{lem:speed2d} (dotted), and the relative state error at $T=1$ under exact evolution (dashed) for $32\times32$ and $64\times64$ grids. (b) Kinetic energy from the statevector simulator on a $16\times16$ grid with $M=80$ steps for $K_x=K_y=1,2,4$, compared to the exact classical solution. (c) Logical CNOT count of one two-dimensional time step versus $n=n_x+n_y$, with least-squares fits.}\label{fig:2d}
\end{figure}

We evaluate the two-dimensional extension of \cref{sec:twod} with a coefficient that varies in both directions, $a(x,y)=1+0.5\sin(2\pi x)\cos(2\pi y)$, on square grids with $n_x=n_y$ and square tiles, $K_x=K_y$, each split into two triangles. The field starts from $p(x,y,0)=\cos(2\pi x)\cos(2\pi y)$ at rest. We first extract the $3N\times3N$ block of one time step \cref{eq:U2d} on the clean-ancilla subspace for $N_x=N_y=4$ and $8$ and $K_x=1,2,4$. The block matches the Strang matrix of the triangle-approximated wave speed to within $1.7\times10^{-14}$ and is unitary to within $3.6\times10^{-14}$, which confirms the circuits of \cref{eq:angles2d}, including the triangle flag. For the exact wave speed on an $8\times8$ grid, the one-step error of \cref{eq:U2d} is $4.3\times10^{-3}$, $5.3\times10^{-4}$, and $6.7\times10^{-5}$ for $\Delta t=0.02$, $0.01$, and $0.005$, decreasing by a factor of eight per halving, which confirms second-order accuracy.

\Cref{fig:2d}(a) shows the effect of the number of tiles. The wave-speed error of the triangle approximation stays below the bound $h_K^2\|\nabla^2w\|_\infty/4$ of \cref{lem:speed2d} for every $K_x$ and decays as $O(K_x^{-2})$, from $0.135$ for $K_x=4$ to $0.047$, $0.013$, and $0.0034$ for $K_x=8$, $16$, and $32$; for $K_x\ge16$ it is within $4\%$ of the bound, which shows that the bound is tight. The relative state error at $T=1$ is nearly the same for both grids, $0.14$ for $K_x=4$, $0.06$ for $K_x=8$, and $0.013$ and $0.016$ for $K_x=16$, and it reaches $0.0032$ for $K_x=32$, which shows that, as in one dimension, the number of tiles depends on the smoothness of the wave speed rather than on the grid. Panel~(b) shows the kinetic energy, i.e., the energy $(\|\bm v_x\|^2+\|\bm v_y\|^2)/(2N)$ of the two auxiliary components, computed on the simulator for a $16\times16$ grid, which uses $15$ to $17$ qubits. One tile drifts away from the exact solution after the first period, and the maximum KE error decreases from $0.050$ for $K_x=1$ to $0.025$ for $K_x=2$ and $0.0049$ for $K_x=4$, where the circuit reproduces the exact energy exchange. The probability leaked out of the clean subspace is at most $2.0\times10^{-11}$. Panel~(c) confirms \cref{thm:cost2d}: the logical CNOT count of one time step is exactly $174n$ for $K=1$ and $1254n+684$ for $K=4\times4$ tiles, linear in $n=n_x+n_y$.

\section{Conclusion}\label{sec:conclusion}

We developed two quantum circuits for wave propagation on periodic grids
with spatially varying wave speed. The main result is that a controlled
shift brings the two amplitudes coupled across each grid edge to the same
spatial address. A single position-dependent rotation followed by the
inverse shift then implements the weighted-shift propagator exactly for
arbitrary edge weights. On a one-dimensional grid of $N=2^n$ points, using
$K$ linear segments to represent the wave speed reduces the gate count per
Strang step from $O(Kn^2)$ for the carry-based circuit to $O(Kn)$ for the
shift-conjugated circuit. The latter also achieves $O(Kn)$ depth on any
hardware topology containing a path of $2n$ qubits. Thus, for fixed $K$,
both gate count and depth grow logarithmically with the grid size. In two
dimensions, applying the same construction along each coordinate gives
$O(Kn)$ logical gates per step, where $K$ is the total number of tiles
and $n$ is the total number of spatial qubits.

The error analysis separates the effects of approximating the medium and
advancing the solution in time. For a smooth one-dimensional wave speed,
linear interpolation on $K$ segments gives an $O(K^{-2})$ coefficient
error. Its contribution to the error in the displacement potential is
$O(T/K^2)$ up to time $T$, with a constant independent of the grid
resolution. The number of Strang steps controls the time-stepping error.
In the numerical tests at $T=1$, increasing $K$ from $4$ to $32$ reduced
the relative state error due to coefficient interpolation from $6.3\%$
to $0.24\%$ on the $64$-point grid and from $6.0\%$ to $0.31\%$ on the
$256$-point grid.

At $n=12$ and $K=4$, the shift-conjugated circuit used $732$ logical
CNOT gates per step, compared with $4{,}932$ for the carry-based circuit.
In two dimensions, a $16\times16$ simulation with $4\times4$ tiles
reproduced the reference kinetic energy with a maximum absolute error
of $0.0049$. For the $K=1$ circuit, transpilation to the native gates of
IBM Miami, IBM Torino, and IBM Brisbane gave two-qubit gate counts that
grew linearly with $n$ over the tested range.

Our next step is to run the one-dimensional circuit with $K>1$ on IBM
hardware and measure kinetic energy in a receiver region as a pulse
passes through it. Comparing the measured energy and pulse arrival time
with a classical reference will let us quantify how coefficient
resolution, circuit depth, and measurement cost affect accuracy. For
layered media, we will test adaptive segments with endpoints at material
interfaces and develop shift circuits for nonperiodic boundaries. We
will also implement the proposed three-dimensional construction and
report its gate count and compare its predicted observables with a classical finite-difference solution.

The same spatial operator also arises in diffusion and steady conduction
in heterogeneous media. For a positive coefficient $a(\bm{x})$, let
$L_a u=-\nabla\cdot(a(\bm{x})\nabla u)$. The wave equation studied here
has the form $p_{tt}=-L_a p$, while $u_t=-L_a u$ describes diffusion
and $L_a u=f$ gives the steady response to a source $f$. Our wave
Hamiltonian already contains the weighted differences needed to
discretize $L_a$. A natural question is whether our shift and coefficient
circuits can be reused to simulate diffusion and elliptic problems with comparable scaling of the gate counts. 
\section*{Acknowledgments}
The work is supported by NSF Grant DMS-2411120.

\bibliographystyle{unsrt}
\bibliography{refs}

@article{berry2015,
  author  = {Berry, Dominic W. and Childs, Andrew M. and Cleve, Richard and Kothari, Robin and Somma, Rolando D.},
  title   = {Simulating {H}amiltonian dynamics with a truncated {T}aylor series},
  journal = {Physical Review Letters},
  volume  = {114},
  pages   = {090502},
  year    = {2015}
}

@article{childs2021pde,
  author  = {Childs, Andrew M. and Liu, Jin-Peng and Ostrander, Aaron},
  title   = {High-precision quantum algorithms for partial differential equations},
  journal = {Quantum},
  volume  = {5},
  pages   = {574},
  year    = {2021}
}

@inproceedings{cleve2000fast,
  author    = {Cleve, Richard and Watrous, John},
  title     = {Fast parallel circuits for the quantum {F}ourier transform},
  booktitle = {Proceedings of the 41st Annual Symposium on Foundations of Computer Science (FOCS)},
  pages     = {526--536},
  year      = {2000},
  note      = {arXiv:quant-ph/0006004}
}

@article{nam2020approximate,
  author  = {Nam, Yunseong and Su, Yuan and Maslov, Dmitri},
  title   = {Approximate quantum {F}ourier transform with ${O}(n\log(n))$ {T} gates},
  journal = {npj Quantum Information},
  volume  = {6},
  pages   = {26},
  year    = {2020}
}

@article{childs2021trotter,
  author  = {Childs, Andrew M. and Su, Yuan and Tran, Minh C. and Wiebe, Nathan and Zhu, Shuchen},
  title   = {Theory of {T}rotter error with commutator scaling},
  journal = {Physical Review X},
  volume  = {11},
  pages   = {011020},
  year    = {2021}
}

@techreport{coppersmith1994,
  author      = {Coppersmith, Don},
  title       = {An approximate {F}ourier transform useful in quantum factoring},
  institution = {IBM Research},
  number      = {RC19642},
  year        = {1994}
}

@article{costa2019,
  author  = {Costa, Pedro C. S. and Jordan, Stephen and Ostrander, Aaron},
  title   = {Quantum algorithm for simulating the wave equation},
  journal = {Physical Review A},
  volume  = {99},
  pages   = {012323},
  year    = {2019}
}

@misc{draper2000,
  author = {Draper, Thomas G.},
  title  = {Addition on a quantum computer},
  note   = {arXiv:quant-ph/0008033},
  year   = {2000}
}

@book{gustafsson1995,
  author    = {Gustafsson, Bertil and Kreiss, Heinz-Otto and Oliger, Joseph},
  title     = {Time Dependent Problems and Difference Methods},
  publisher = {Wiley},
  year      = {1995}
}

@book{leveque2002,
  author    = {LeVeque, Randall J.},
  title     = {Finite Volume Methods for Hyperbolic Problems},
  publisher = {Cambridge University Press},
  year      = {2002}
}

@article{lloyd1996,
  author  = {Lloyd, Seth},
  title   = {Universal quantum simulators},
  journal = {Science},
  volume  = {273},
  pages   = {1073--1078},
  year    = {1996}
}

@article{low2019,
  author  = {Low, Guang Hao and Chuang, Isaac L.},
  title   = {Hamiltonian simulation by qubitization},
  journal = {Quantum},
  volume  = {3},
  pages   = {163},
  year    = {2019}
}

@article{maslov2016,
  author  = {Maslov, Dmitri},
  title   = {Advantages of using relative-phase {T}offoli gates with an application to multiple control {T}offoli optimization},
  journal = {Physical Review A},
  volume  = {93},
  pages   = {022311},
  year    = {2016}
}

@article{montanaro2016,
  author  = {Montanaro, Ashley and Pallister, Sam},
  title   = {Quantum algorithms and the finite element method},
  journal = {Physical Review A},
  volume  = {93},
  pages   = {032324},
  year    = {2016}
}

@article{mottonen2004,
  author  = {M{\"o}tt{\"o}nen, Mikko and Vartiainen, Juha J. and Bergholm, Ville and Salomaa, Martti M.},
  title   = {Quantum circuits for general multiqubit gates},
  journal = {Physical Review Letters},
  volume  = {93},
  pages   = {130502},
  year    = {2004}
}

@book{nielsen2010,
  author    = {Nielsen, Michael A. and Chuang, Isaac L.},
  title     = {Quantum Computation and Quantum Information},
  edition   = {10th anniversary},
  publisher = {Cambridge University Press},
  year      = {2010}
}

@misc{qiskit2024,
  author = {Javadi-Abhari, Ali and others},
  title  = {Quantum computing with {Q}iskit},
  note   = {arXiv:2405.08810},
  year   = {2024}
}

@article{arseniev2025variable,
  author  = {Arseniev, Boris and Zacharov, Igor},
  title   = {Quantum Simulation of Variable-Speed Multidimensional Wave Equations via {Clifford}-Assisted {Pauli} Decomposition},
  journal = {Quantum Reports},
  year    = {2025},
  volume  = {7},
  number  = {4},
  pages   = {47},
  doi     = {10.3390/quantum7040047}
}

@article{sato2025spatial,
  author  = {Sato, Yuki and Tezuka, Hiroyuki and Kondo, Ruho and Yamamoto, Naoki},
  title   = {Quantum algorithm for partial differential equations of nonconservative systems with spatially varying parameters},
  journal = {Physical Review Applied},
  year    = {2025},
  volume  = {23},
  pages   = {014063},
  doi     = {10.1103/PhysRevApplied.23.014063}
}

@book{rivlin1981,
  author    = {Rivlin, Theodore J.},
  title     = {An Introduction to the Approximation of Functions},
  publisher = {Dover},
  year      = {1981}
}

@misc{shringi2026structure,
  author       = {Shringi, Abhishek and Wu, Hsuan-Cheng and Shokry, Ahmed
                  and Li, Xiantao and Kandemir, Mahmut Taylan},
  title        = {Structure-Preserving Quantum Simulation of Wave Equations
                  on a Trapped-Ion Processor},
  year         = {2026},
  howpublished = {arXiv:2607.28499 [quant-ph]},
  doi          = {10.48550/arXiv.2607.28499}
}

@misc{pdebook,
  author = {Li, Xiantao},
  title = {{A Quantum Path to Partial Differential Equations}},
  howpublished = {Open book manuscript and lecture notes},
  year = {2026},
  eprint = {2607.09639},
  archivePrefix = {arXiv},
  url = {https://arxiv.org/abs/2607.09639},
  note = {\href{https://quantumpde.org/}{Companion site and source archive}},
}

@misc{sato2024,
  author = {Sato, Yuki and Kondo, Ruho and Hamamura, Ikko and Onodera, Tamiya and Yamamoto, Naoki},
  title  = {Hamiltonian simulation for hyperbolic partial differential equations by scalable quantum circuits},
  note   = {arXiv:2402.18398},
  year   = {2024}
}

@article{strang1968,
  author  = {Strang, Gilbert},
  title   = {On the construction and comparison of difference schemes},
  journal = {SIAM Journal on Numerical Analysis},
  volume  = {5},
  number  = {3},
  pages   = {506--517},
  year    = {1968}
}

@article{suau2021,
  author  = {Suau, Adrien and Staffelbach, Gabriel and Calandra, Henri},
  title   = {Practical quantum computing: Solving the wave equation using a quantum approach},
  journal = {ACM Transactions on Quantum Computing},
  volume  = {2},
  number  = {1},
  year    = {2021}
}

@article{virieux2009,
  author  = {Virieux, Jean and Operto, St{\'e}phane},
  title   = {An overview of full-waveform inversion in exploration geophysics},
  journal = {Geophysics},
  volume  = {74},
  number  = {6},
  pages   = {WCC1--WCC26},
  year    = {2009}
}

@misc{arseniev2024high,
  author = {Arseniev, Boris and Guskov, Dmitry and Sengupta, Richik and Zacharov, Igor},
  title  = {High order schemes for solving partial differential equations on a quantum computer},
  note   = {arXiv:2412.19232},
  year   = {2024}
}

@article{schade2024elastic,
  author  = {Schade, Malte and B{\"o}sch, Cyrill and Hapla, V{\'a}clav and Fichtner, Andreas},
  title   = {A quantum computing concept for 1-{D} elastic wave simulation with exponential speedup},
  journal = {Geophysical Journal International},
  volume  = {238},
  number  = {1},
  pages   = {321--333},
  year    = {2024},
  doi     = {10.1093/gji/ggae160}
}

@article{wright2024noisy,
  author  = {Wright, Lewis and Mc Keever, Conor and First, Jeremy T. and Johnston, Rory and Tillay, Jeremy and Chaney, Skylar and Rosenkranz, Matthias and Lubasch, Michael},
  title   = {Noisy intermediate-scale quantum simulation of the one-dimensional wave equation},
  journal = {Physical Review Research},
  volume  = {6},
  number  = {4},
  pages   = {043169},
  year    = {2024},
  doi     = {10.1103/PhysRevResearch.6.043169}
}

@article{lubasch2025fourier,
  title={Quantum circuits for partial differential equations in Fourier space},
  author={Lubasch, Michael and Kikuchi, Yuta and Wright, Lewis and Mc Keever, Conor},
  journal={Physical Review Research},
  volume={7},
  number={4},
  pages={043326},
  year={2025},
  publisher={APS}
}

@article{zanger2021quantum,
  author  = {Zanger, Benjamin and Mendl, Christian B. and Schulz, Martin and Schreiber, Martin},
  title   = {Quantum algorithms for solving ordinary differential equations via classical integration methods},
  journal = {Quantum},
  volume  = {5},
  pages   = {502},
  year    = {2021},
  doi     = {10.22331/q-2021-07-13-502}
}

@article{schillo2025variational,
  author  = {Schillo, Niclas and Sturm, Andreas},
  title   = {Variational quantum algorithms for differential equations on a noisy quantum computer},
  journal = {IEEE Transactions on Quantum Engineering},
  year    = {2025},
  note    = {arXiv:2405.02069}
}

@article{gerritsma2010dirac,
  author  = {Gerritsma, R. and Kirchmair, G. and Z{\"a}hringer, F. and Solano, E. and Blatt, R. and Roos, C. F.},
  title   = {Quantum simulation of the {D}irac equation},
  journal = {Nature},
  volume  = {463},
  pages   = {68--71},
  year    = {2010},
  doi     = {10.1038/nature08688}
}

@article{gerritsma2011klein,
  author  = {Gerritsma, R. and Lanyon, B. P. and Kirchmair, G. and Z{\"a}hringer, F. and Hempel, C. and Casanova, J. and Garc{\'i}a-Ripoll, J. J. and Solano, E. and Blatt, R. and Roos, C. F.},
  title   = {Quantum simulation of the {K}lein paradox with trapped ions},
  journal = {Physical Review Letters},
  volume  = {106},
  pages   = {060503},
  year    = {2011},
  doi     = {10.1103/PhysRevLett.106.060503}
}

@misc{kapil2018quantum,
  author = {Kapil, Manik and Behera, Bikash K. and Panigrahi, Prasanta K.},
  title  = {Quantum simulation of {K}lein {G}ordon equation and observation of {K}lein paradox in {IBM} quantum computer},
  note   = {arXiv:1807.00521},
  year   = {2018}
}

\appendix
\section{Proofs}\label{app:proofs}

In this appendix, we give the proofs of the lemmas and theorems of \cref{sec:background,sec:twod,sec:error}.

\paragraph{Proof of \cref{lem:eps}.} Fix a segment $[\xi_0,\xi_1]=[s/K,(s+1)/K]$ of length $h_K=1/K$. By \cref{eq:line,eq:lsq}, $\widetilde w$ is the linear interpolant of $w$ at $\xi_0$ and $\xi_1$. For every $\xi$ in the segment, the interpolation error satisfies~\cite{rivlin1981}
\[
  w(\xi)-\widetilde w(\xi)=\tfrac12\,w''(\eta)\,(\xi-\xi_0)(\xi-\xi_1)\quad\text{for some }\eta\in[\xi_0,\xi_1],
\]
and $|(\xi-\xi_0)(\xi-\xi_1)|\le h_K^2/4$. Hence $|w(\xi)-\widetilde w(\xi)|\le h_K^2\|w''\|_\infty/8=\|w''\|_\infty/(8K^2)$. Evaluating at the grid points $\xi=j/N$ gives \cref{eq:eps}. \qed

\paragraph{Proof of \cref{lem:strang}.} Write $A=\Hloc$ and $B=\Hsh$, so that $U(\Delta t)=e^{-iA\Delta t/2}e^{-iB\Delta t}e^{-iA\Delta t/2}$. The local error of the symmetric second-order product formula satisfies~\cite{childs2021trotter}
\[
  \bigl\|U(\Delta t)-e^{-iH\Delta t}\bigr\|\le\frac{\Delta t^3}{12}\bigl\|[B,[B,A]]\bigr\|+\frac{\Delta t^3}{24}\bigl\|[A,[A,B]]\bigr\| .
\]
For any operators $X$ and $Y$, $\|[X,[X,Y]]\|\le4\|X\|^2\|Y\|$, and $\|A\|=\|B\|=\Lambda$, so the local error is at most $\bigl(\frac4{12}+\frac4{24}\bigr)\Lambda^3\Delta t^3=\frac12\Lambda^3\Delta t^3$. Since all factors are unitary, the errors of the $M$ steps add up (telescoping),
\[
  \bigl\|U(\Delta t)^M-e^{-iHT}\bigr\|\le M\,\bigl\|U(\Delta t)-e^{-iH\Delta t}\bigr\|\le\frac{M}{2}\Lambda^3\Bigl(\frac TM\Bigr)^3=\frac{(\Lambda T)^3}{2M^2}.
\]
The right-hand side is at most $\epsilon$ when $M\ge\sqrt{(\Lambda T)^3/(2\epsilon)}$. With $\Lambda=Nw_{\max}$, this is $M=O\bigl(w_{\max}^{3/2}T^{3/2}N^{3/2}\epsilon^{-1/2}\bigr)$. \qed

\paragraph{Proof of \cref{thm:sol}.} Let $z=u_t$. Then $z_{tt}=w^2(x)z_{xx}$. Define the weighted energy
\[
  E_z(t)=\frac12\int_\Omega\left(\frac{z_t^2}{w^2}+z_x^2\right)dx .
\]
By the periodic boundary condition on $\Omega$ and integration by parts,
\[
  E_z'(t)=\int_\Omega\left(\frac{z_tz_{tt}}{w^2}+z_xz_{xt}\right)dx=\int_\Omega\bigl(z_tz_{xx}+z_xz_{xt}\bigr)dx=0 .
\]
Thus, $E_z(t)$ is independent of time $t$. Furthermore, since $z_t=u_{tt}=w^2u_{xx}$,
\[
  2E_z(t)=\int_\Omega\Bigl(|w(x)u_{xx}(t)|^2+|u_{tx}(t)|^2\Bigr)dx=\|wu_{xx}(t)\|_2^2+\|u_{tx}(t)\|_2^2 .
\]
At time $t=0$, we know $u(x,0)=f(x)$ and $u_t(x,0)=g(x)$, so
\[
  \|wu_{xx}(t)\|_2^2+\|u_{tx}(t)\|_2^2=\|wf_{xx}\|_2^2+\|g_x\|_2^2=R^2 .
\]
Thus, for every $t$,
\begin{equation}\label{eq:norm_bound_initial}
  \|wu_{xx}(t)\|_2\le R,\qquad \|u_{tx}(t)\|_2\le R,\qquad \|g_x\|_2\le R .
\end{equation}

Define the error
\begin{equation}\label{eq:error_e_def}
  e(t,x)\coloneqq\widetilde u(t,x)-u(t,x).
\end{equation}
We have $e(0)=e_t(0)=0$. Furthermore,
\[
  e_{tt}=\widetilde w^2(x)\widetilde u_{xx}-w^2(x)u_{xx}=\widetilde w^2(x)e_{xx}+\bigl(\widetilde w^2(x)-w^2(x)\bigr)u_{xx}.
\]
Define
\[
  E_e(t)\coloneqq\frac12\left(\left\|\frac{e_t}{\widetilde w}\right\|_2^2+\|e_x\|_2^2\right).
\]
Since $\widetilde w(x)$ is time-independent, periodicity and integration by parts give $\int_\Omega e_xe_{xt}\,dx=-\int_\Omega e_te_{xx}\,dx$, and therefore
\begin{align*}
  E_e'(t)&=\int_\Omega\left(\frac{e_te_{tt}}{\widetilde w^2}-e_te_{xx}\right)dx
  =\int_\Omega\left(e_te_{xx}+\frac{\widetilde w^2-w^2}{\widetilde w^2}\,u_{xx}e_t-e_te_{xx}\right)dx\\
  &=\int_\Omega\left(\frac{\widetilde w^2-w^2}{\widetilde w}\,u_{xx}\right)\left(\frac{e_t}{\widetilde w}\right)dx
  \le\left\|\frac{\widetilde w^2-w^2}{\widetilde w}\,u_{xx}\right\|_2\left\|\frac{e_t}{\widetilde w}\right\|_2
  \le\frac{\delta}{c}\,\|u_{xx}(t)\|_2\sqrt{2E_e(t)} .
\end{align*}
Thus, whenever $E_e(t)>0$,
\[
  \frac{d}{dt}\sqrt{2E_e(t)}=\frac{E_e'(t)}{\sqrt{2E_e(t)}}\le\frac{\delta}{c}\,\|u_{xx}(t)\|_2 .
\]
Since $E_e(0)=0$, integrating in time and using the definition of $E_e$ gives
\[
  \|e_x(t)\|_2\le\sqrt{2E_e(t)}\le\int_0^t\frac{\delta}{c}\,\|u_{xx}(s)\|_2\,ds .
\]
Note that $c\|u_{xx}\|_2\le\|wu_{xx}\|_2\le R$ by \cref{eq:norm_bound_initial}. We conclude that
\begin{equation}\label{eq:bound_ex}
  \|e_x(t)\|_2\le\frac{\delta}{c}\int_0^t\frac{R}{c}\,ds=\frac{\delta Rt}{c^2}.
\end{equation}

The energy controls $e$ only up to a constant, which we bound next. For a continuous weight $\rho>0$ on $\Omega$, define the weighted mean of $q\in\{\ell\in H^1(\Omega):\ell(0)=\ell(L)\}$ by
\[
  \mu_\rho(q)\coloneqq\frac{\int_\Omega\rho(x)q(x)\,dx}{\int_\Omega\rho(x)\,dx}.
\]
By the intermediate value theorem, there exists $x^*\in\Omega$ such that $q(x^*)=\mu_\rho(q)$. Thus,
\begin{equation}\label{eq:infty-to-L2}
  |q(x)-\mu_\rho(q)|=|q(x)-q(x^*)|=\left|\int_{x^*}^xq_x(y)\,dy\right|\le\int_\Omega|q_x(y)|\,dy\le\sqrt L\,\|q_x\|_2 .
\end{equation}
We pick
\[
  \rho(x)=\frac1{w^2(x)},\qquad\widetilde\rho(x)=\frac1{\widetilde w^2(x)}.
\]
Then
\[
  \int_\Omega\rho\,u_{tt}\,dx=\int_\Omega u_{xx}\,dx=u_x(t,L)-u_x(t,0)=0 .
\]
Combining with the initial conditions, one has
\[
  \int_\Omega\rho(x)u(t,x)\,dx=\int_\Omega\rho(x)\bigl(f(x)+tg(x)\bigr)dx .
\]
Similarly,
\[
  \int_\Omega\widetilde\rho(x)\widetilde u(t,x)\,dx=\int_\Omega\widetilde\rho(x)\bigl(f(x)+tg(x)\bigr)dx .
\]
Let
\[
  F(t,x)\coloneqq f(x)+tg(x)-u(t,x).
\]
From the above calculations, for any time $t$,
\begin{equation}\label{eq:F_integral_rho}
  \int_\Omega\rho(x)F(t,x)\,dx=0 .
\end{equation}
Since $e=\widetilde u-u$,
\[
  \int_\Omega\widetilde\rho\,e\,dx=\int_\Omega\widetilde\rho\,(\widetilde u-u)\,dx=\int_\Omega\widetilde\rho\,(f+tg-u)\,dx=\int_\Omega\widetilde\rho\,F\,dx=\int_\Omega(\widetilde\rho-\rho)F\,dx .
\]
Note that
\[
  |\widetilde\rho(x)-\rho(x)|=\left|\frac1{\widetilde w^2(x)}-\frac1{w^2(x)}\right|=\frac{|\widetilde w^2(x)-w^2(x)|}{w^2(x)\,\widetilde w^2(x)}\le\frac{\delta}{c^2}\cdot\frac1{\widetilde w^2(x)}=\frac{\delta}{c^2}\,\widetilde\rho(x).
\]
Thus, at any fixed time $t$,
\begin{equation}\label{eq:bound_mu_e}
  \bigl|\mu_{\widetilde\rho}(e(t))\bigr|=\frac{\left|\int_\Omega(\widetilde\rho-\rho)F\,dx\right|}{\int_\Omega\widetilde\rho\,dx}\le\frac{\delta}{c^2}\,\|F(t)\|_\infty\,\frac{\int_\Omega\widetilde\rho\,dx}{\int_\Omega\widetilde\rho\,dx}=\frac{\delta}{c^2}\,\|F(t)\|_\infty .
\end{equation}
The natural follow-up target is to bound $\|F\|_\infty$. From \cref{eq:F_integral_rho}, $\mu_\rho(F_t)=0$, and $F_t=g-u_t$ by the definition of $F$. Then, by \cref{eq:infty-to-L2,eq:norm_bound_initial},
\[
  \|F_t\|_\infty=\|F_t-\mu_\rho(F_t)\|_\infty\le\sqrt L\,\|\partial_xF_t\|_2=\sqrt L\,\|g_x-u_{tx}\|_2\le\sqrt L\bigl(\|g_x\|_2+R\bigr).
\]
Since $F(0)=0$,
\begin{equation}\label{eq:bound_F}
  \|F(t)\|_\infty\le\int_0^t\|F_t(s)\|_\infty\,ds\le\sqrt L\bigl(\|g_x\|_2+R\bigr)t .
\end{equation}
We combine \cref{eq:infty-to-L2,eq:bound_ex,eq:bound_mu_e,eq:bound_F}:
\begin{align*}
  \|e(t)\|_\infty&\le\|e(t)-\mu_{\widetilde\rho}(e(t))\|_\infty+\bigl|\mu_{\widetilde\rho}(e(t))\bigr|\le\sqrt L\,\|e_x(t)\|_2+\bigl|\mu_{\widetilde\rho}(e(t))\bigr|\\
  &\le\sqrt L\,\frac{\delta Rt}{c^2}+\frac{\delta t}{c^2}\sqrt L\bigl(\|g_x\|_2+R\bigr)=\frac{\sqrt L\,\delta t}{c^2}\bigl(2R+\|g_x\|_2\bigr)\le\frac{3\sqrt L\,\delta tR}{c^2}.
\end{align*}
Since
\[
  |\widetilde w^2-w^2|=|\widetilde w-w|\,|\widetilde w+w|\le2C|\widetilde w-w|,
\]
we know $\delta\le2C\varepsilon$. Thus,
\[
  \|e(t)\|_\infty\le\frac{6\sqrt L\,CR\,t}{c^2}\,\varepsilon .
\]
Taking the supremum over $0\le t\le T$ gives \cref{eq:speed-stability}. \qed

\paragraph{Proof of \cref{lem:speed2d}.} Fix a triangle $\mathcal T$ with vertices $\bm v_1,\bm v_2,\bm v_3$. For any $\bm x\in\mathcal T$, let $\lambda_1,\lambda_2,\lambda_3$ be its barycentric coordinates. Then
\[
  \lambda_i\ge0,\qquad\sum_{i=1}^3\lambda_i=1,\qquad\sum_{i=1}^3\lambda_i\bm v_i=\bm x .
\]
Since $\widetilde w$ is affine on $\mathcal T$ and agrees with $w$ at its vertices, we have
\[
  \widetilde w(\bm x)=\sum_{i=1}^3\lambda_iw(\bm v_i).
\]
By Taylor's theorem,
\[
  w(\bm v_i)=w(\bm x)+\nabla w(\bm x)\cdot(\bm v_i-\bm x)+r_i,\qquad
  r_i=\int_0^1(1-s)\,(\bm v_i-\bm x)^T\,\nabla^2w\bigl(\bm x+s(\bm v_i-\bm x)\bigr)\,(\bm v_i-\bm x)\,ds .
\]
Consequently,
\[
  |r_i|\le\frac12\,\|\nabla^2w\|_\infty\,\|\bm v_i-\bm x\|_2^2 .
\]
Multiplying the Taylor expansions by $\lambda_i$ and summing, the first-order terms cancel out because $\sum_i\lambda_i(\bm v_i-\bm x)=0$. Thus,
\begin{equation}\label{eq:interpolation_error_2D}
  |w(\bm x)-\widetilde w(\bm x)|\le\frac12\,\|\nabla^2w\|_\infty\sum_{i=1}^3\lambda_i\|\bm v_i-\bm x\|_2^2 .
\end{equation}
Let $\bm o$ be the center of the square containing $\mathcal T$. Since the square has side length $h_K$, each vertex satisfies $\|\bm v_i-\bm o\|_2^2=h_K^2/2$. Using the identities for the barycentric coordinates, we obtain
\begin{align*}
  \sum_{i=1}^3\lambda_i\|\bm v_i-\bm x\|_2^2
  &=\sum_{i=1}^3\lambda_i\|(\bm v_i-\bm o)-(\bm x-\bm o)\|_2^2
  =\sum_{i=1}^3\lambda_i\|\bm v_i-\bm o\|_2^2-\|\bm x-\bm o\|_2^2\\
  &=\frac{h_K^2}{2}-\|\bm x-\bm o\|_2^2\le\frac{h_K^2}{2}.
\end{align*}
Combining this bound with \cref{eq:interpolation_error_2D} gives
\[
  |w(\bm x)-\widetilde w(\bm x)|\le\frac{h_K^2}{4}\,\|\nabla^2w\|_\infty .
\]
Since this holds on every triangle, taking the supremum over $\Omega$ yields \cref{eq:eps2d}. \qed

\end{document}